%% file: main.tex
\input{preamble}

\makeatletter
\def\@maketitle{%
  \newpage
  \begin{center}%
    {\Large\bf \@title\par}%
    \vskip 1.2em
    {\large\it \lineskip .5em
     \begin{tabular}[t]{c}\@author\end{tabular}\par}%
  \end{center}%
  \vskip 1.5em}
\makeatother

\author{
  Divyanshu Saxena$^{1}$, Eric Hayden Campbell$^{2}$, Sujay Yadalam$^{2}$, Shruti Narwaney$^{2}$,\\
  Diego Wearden$^{2}$, Rishabh Iyer$^{1}$, Isil Dillig$^{2}$, Aditya Akella$^{2}$\\[0.6em]
  $^{1}$University of California, Berkeley \qquad $^{2}$University of Texas at Austin
}

\date{}

\title{\Large \bf Runtime Performance Introspection for Specialized OS Policies}

\begin{document}

\maketitle

\input{sections/abstract}

\input{sections/intro}

\input{sections/challenges}

\input{sections/perfguards}
\input{sections/design}

\input{sections/systems}

\input{sections/evaluation}
\input{sections/relatedwork}

\input{sections/summary}

\bibliographystyle{plain}
\bibliography{main}

\clearpage
\input{sections/appendix-setup}
\input{sections/appendix-proofs}

\input{sections/appendix-specs}

\end{document}

%% file: preamble.tex
 \documentclass[letterpaper,twocolumn,10pt]{article}
\usepackage{usenix2020}
\usepackage[varqu]{zi4}

\hypersetup{
    colorlinks=true,
    linkcolor=blue,
    filecolor=blue,
    urlcolor=blue,
    citecolor=blue
}
\usepackage{amsfonts}
\usepackage{nicefrac}
\usepackage{enumitem}
\usepackage{graphicx}

\usepackage{soul}

\usepackage{xspace}
\usepackage{mathpartir}
\usepackage{makecell}
\usepackage{listings}
\usepackage{subfig}
\usepackage[most]{tcolorbox}
\usepackage{syntax}
\usepackage{array}
\usepackage{amsmath}
\usepackage{colortbl}
\usepackage{booktabs}
\usepackage{changepage}
\usepackage{multirow}
\usepackage{wrapfig}
\usepackage[small, compact]{titlesec}

\usepackage[font={small},skip=1ex]{caption}
\usepackage[export]{adjustbox}
\usepackage{algorithm}
\usepackage[noend]{algpseudocode}
\usepackage{amsthm}
\usepackage{thmtools}

\usepackage{cleveref}
\crefname{appendix}{Appendix}{Appendices}
\Crefname{appendix}{Appendix}{Appendices}
\crefname{subappendix}{Appendix}{Appendices}
\Crefname{subappendix}{Appendix}{Appendices}
\crefname{subsubappendix}{Appendix}{Appendices}
\Crefname{subsubappendix}{Appendix}{Appendices}

\newcommand{\handlemath}[1]{\relax\ifmmode #1\else $#1$\fi}

\newcommand{\concisepara}[1]{\smallskip\noindent\textbf{\textit{#1}}}

\makeatletter
\g@addto@macro\normalsize{%
  \setlength\abovedisplayskip{4pt plus 2pt minus 2pt}%
  \setlength\belowdisplayskip{4pt plus 2pt minus 2pt}%
  \setlength\abovedisplayshortskip{2pt plus 1pt}%
  \setlength\belowdisplayshortskip{2pt plus 1pt minus 1pt}}
\makeatother

\newcommand{\name}{PerfGuard\xspace}
\newcommand{\Name}{PerfGuard\xspace}
\newcommand{\lang}{PDL\xspace}
\newcommand{\langfull}{PerfGuard Description Language}

\let\oldtt\tt
\renewcommand{\tt}{\oldtt\small}

\newcommand{\req}[1]{{\it \textbf{#1}}}

\newcommand{\policy}{\ensuremath{\pi}}

\newcommand{\guardrail}{\ensuremath{G}}
\newcommand{\property}{\ensuremath{P}}
\newcommand{\repair}{\ensuremath{R}}
\newcommand{\repairset}{\ensuremath{\mathcal{R}}}
\newcommand{\objective}{\ensuremath{\Phi}}

\newcommand{\contract}{\ensuremath{C}}
\newcommand{\witness}[1]{\ensuremath{W_{#1}}}
\newcommand{\witnessval}{\ensuremath{w}}
\newcommand{\witnessthreshold}{\ensuremath{\lambda}}
\newcommand{\metric}{\ensuremath{M}}

\newcommand{\metricthreshold}{\ensuremath{\mu}}

\makeatletter
\newcommand{\window}[1]{\ensuremath{\gr@window#1\@nil}}
\def\gr@window#1,#2\@nil{#1:#2}
\makeatother

\newcounter{guardcount}
\crefname{guardcount}{Listing}{Listings}
\Crefname{guardcount}{Listing}{Listings}

\newtcblisting{dslbox}[1][]{
  listing only,
  colback=gray!5,
  colframe=black!70,
  boxrule=0.5pt,
  arc=2pt,
  left=2pt,
  right=2pt,
  top=2pt,
  bottom=2pt,
  fonttitle=\small,
  #1,
  listing options={
    language=GuardrailsDSL,
    basicstyle=\ttfamily\small\linespread{0.8}\selectfont,
    columns=fullflexible,
    mathescape=true,
    keepspaces=true,
    showstringspaces=false,
    aboveskip=0pt,
    belowskip=0pt,
    xleftmargin=0pt,
    xrightmargin=0pt,
  }
}

\tcbset{glabel/.code={\refstepcounter{guardcount}\label{#1}}}

\definecolor{dslkeyword}{RGB}{0,92,175}
\definecolor{dsltype}{RGB}{140,60,20}
\definecolor{dslaction}{RGB}{160,30,90}
\definecolor{dslcomment}{RGB}{90,90,90}

\lstdefinelanguage{GuardrailsDSL}{
  sensitive=true,
  alsoletter={_},
  morekeywords=[1]{for,when,witness,check,action,ensures,assert,improves,holdoff,sampling},
  morekeywords=[2]{periodic,on_call,waitfor,first,last,next,normalize,decision,exec_time,arg,read,avg,min,max,sum,abs,frac,tasks,cpus,tid,tgid,cgroup,cpu},
  morekeywords=[3]{Report,Set,Iterative,HillClimb},
  morekeywords=[4]{guardcount},
  keywordstyle=[1]\color{dslkeyword}\bfseries,
  keywordstyle=[2]\color{teal!70!black},
  keywordstyle=[3]\color{dslaction}\bfseries,
  keywordstyle=[4]\color{dsltype}\bfseries,
  keywordstyle=[5]\color{orange!80!black}\bfseries,
  comment=[l]{//},
  commentstyle=\color{dslcomment}\itshape,
  showstringspaces=false,
  keepspaces=true,
  columns=fullflexible,
}

\newcommand*{\circled}[1]{\tikz[baseline=(char.base)]{%
  \node[shape=circle, draw, line width=0.4pt, inner sep=0.5pt, minimum size=1.25em,
        font=\sffamily\fontsize{6.5}{6.5}\selectfont\bfseries] (char) {#1};}}

%% file: sections/abstract.tex
\begin{abstract}
Recent advances in automated code generation have enabled specialized OS policies that exploit workload- and platform-specific characteristics for substantial performance gains.
However, such policies come with a fundamental tradeoff: policies optimized for particular conditions may incur significant performance regressions when deployed elsewhere.
To address this tradeoff, we propose a framework for detecting and correcting OS policy misbehavior at runtime.
Our approach builds on the observation that while policy implementations may vary across specializations, their objectives often remain invariant.
This allows us to monitor policies through kernel-observable signals that capture their intended behavior independently of their implementations.

We establish sufficient conditions under which these signals enable accurate detection and non-degrading repair.
We develop a declarative specification language and a lightweight runtime to realize these mechanisms in Linux.
Our evaluation across multiple OS subsystems demonstrates that this approach mitigates performance regressions of up to three orders of magnitude while preserving the gains of specialization.
Beyond specialized policies, these mechanisms also provide a systematic way to identify and correct performance shortcomings in conventional OS policies.
\end{abstract}

%% file: sections/intro.tex
\section{Introduction}
\label{sec:intro}

Recent advances in the code generation and reasoning capabilities of LLM agents have lowered the cost of specializing OS policies.
Traditionally, specialization required experts to tune heuristics or train and integrate neural policies~\cite{tuning-pacmi25,agentic-tuning-ml4sys25,heimdall-eurosys25,orca-sigcomm20,kml-tos23,kleio-hpdc19,linnos-osdi20}.
This effort was justified when a policy benefited many workloads.
LLM agents can now generate a specialized policy in hours by evaluating and refining its code on a given workload, making it practical to develop policies for narrower operating conditions~\cite{tuxbot-sosp26,schedcp-arxiv25,morphsched-arxiv26}.

The difficulty in deploying these policies is their \emph{brittleness}.
A heuristic can exploit features of the workloads used during development and incur substantial regressions when the workload or hardware configuration changes at deployment~\cite{aichelles-arxiv26,tailor-arxiv26}.
Such regressions are familiar in both learned policies~\cite{canopy-eurosys26,galileo-nsdi26} and hand-written heuristics~\cite{metaopt-nsdi24,metaease-nsdi26}.
For each new specialization, developers must decide whether the gains observed during evaluation justify deploying the policy under conditions they have not tested.
This raises the question we address in this paper: \emph{How can the OS retain the benefits of specialized policies while limiting performance regressions when deployment conditions change?}

\begin{figure}[t]
  \centering
  \includegraphics[width=\columnwidth]{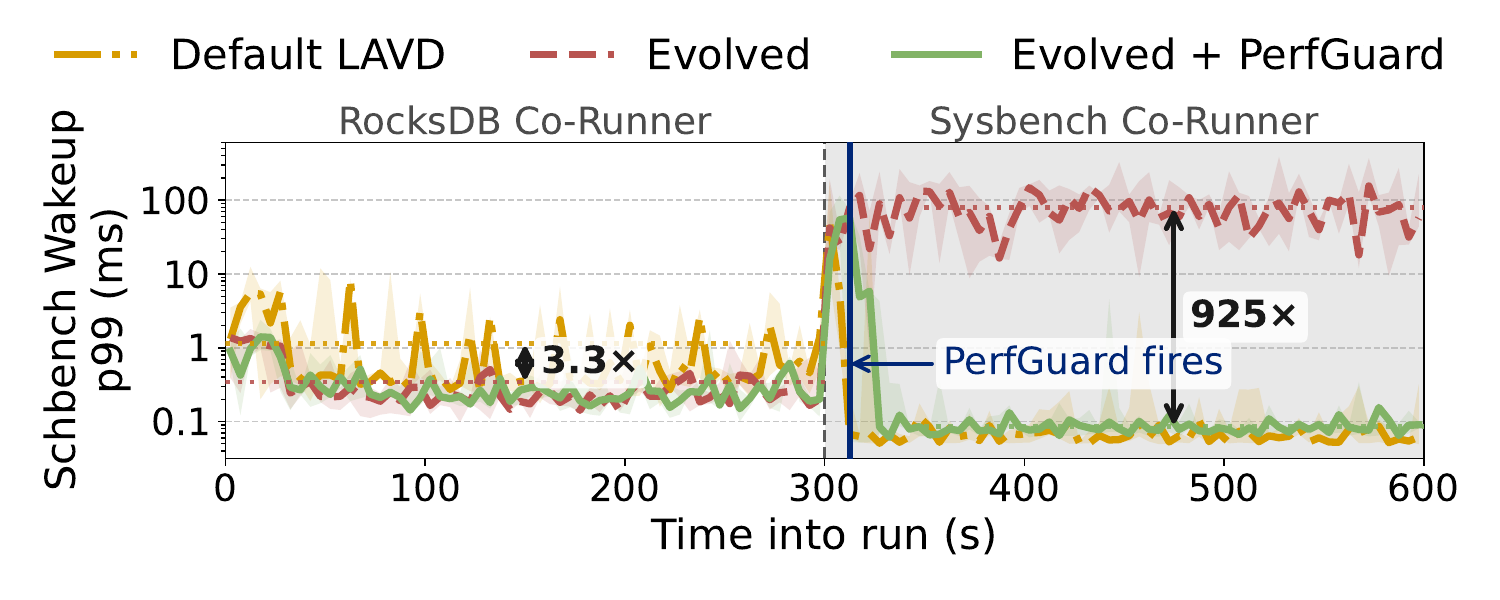}
  \caption{\textbf{Effect of a co-runner change on scheduler performance.}
  The p99 wakeup latency (over 5s periods) of \texttt{schbench} is shown on a log scale; shades show variance across three runs.
  The guarded scheduler falls back to default LAVD after the switch to sysbench.}
  \label{fig:lavd-timeline}
\end{figure}

\Cref{fig:lavd-timeline} illustrates how little needs to change for a specialized policy to lose its advantage.
We used ShinkaEvolve~\cite{shinka-arxiv25} to specialize the function that scores tasks by latency criticality in the LAVD CPU scheduler~\cite{meta-lavd}.
With RocksDB as the co-runner, the evolved scheduler reduced the p99 wakeup latency of \texttt{schbench} by 3.3\(\times\) relative to default LAVD.
When we replaced RocksDB with sysbench at \(t=300\)\,s, leaving everything else unchanged, p99 wakeup latency under the evolved scheduler reached \(925\) times that of default LAVD!
Thorough offline testing can expose more such cases, but cannot alleviate it completely. Thus, the OS still needs to detect policy misbehavior during execution and intervene to limit the resulting degradation.

We introduce \textbf{\Name{}s} (performance guardrails), an OS abstraction that couples a \emph{runtime check} on a policy's objective with a \emph{repair} to invoke when the check fails.
Each \name is associated with a specific policy (its \emph{target}) and runs alongside it in the OS, intervening by adjusting a policy parameter or switching to an alternative policy.
This decouples runtime repair from policy synthesis: the OS can promptly mitigate regressions while policy refinement happens offline.
As illustrated in \Cref{fig:lavd-timeline}, a \name preserves the gains of the evolved LAVD scheduler and promptly falls back to default LAVD when performance degrades following the co-runner switch.

A key observation underlying our approach is that specialization often changes \textit{how} a policy achieves its objective, but \textit{the objective itself remains unchanged}.
For example, specializing the LAVD scheduler on different workloads may use different scoring functions to exploit workload characteristics, yet all must dispatch latency-sensitive threads promptly.
A \name can check this objective by measuring how long these threads wait to run, remaining applicable even as developers revise or replace the scoring function.

While the policy objective defines what to check, three fundamental questions remain about how a \name operates:
(i) how do we \emph{accurately detect} that a policy has fallen short of its objective?
(ii) how can we \emph{repair} the policy without making performance worse?
and (iii) how can we keep \name \emph{overheads low} to retain the benefits of specialization?

Accurate detection requires signals that capture the target policy's shortcomings while remaining indicative of end-to-end performance.
End-to-end metrics alone can obscure shortcomings of the target policy or reflect regressions caused by other policies.
For example, an increase in application latency does not justify replacing the scheduler if the delay is caused by the network (\Cref{sec:challenges:end-to-end}).
A \name therefore performs its runtime check using a \textbf{witness}, a kernel-visible measure of the target policy's objective.
For a given policy input and action, the witness's verdict should be independent of how other policies behave.
Further, when other policies meet their objectives, a better witness value should also imply no worse end-to-end application performance.
In \Cref{sec:design:detection}, we prove that these properties suffice to detect actions that would violate the system objective even if all other policies behaved correctly, without attributing regressions caused elsewhere to the target policy.

Even when a \name correctly identifies a faulty policy,
it must evaluate whether a proposed repair improves performance.
For instance, switching schedulers can worsen latency even when the scheduler is at fault (\Cref{sec:challenges:repair}).
Our key insight is to reuse the witness: the \name applies a candidate repair and retains it only if it improves the witness relative to the original policy.
In \Cref{sec:design:repair}, we show that witness-guided repair preserves or improves end-to-end performance, assuming the workload remains stationary during repair and other policies do not misbehave.

To prevent monitoring costs from eroding specialization gains, we develop a hybrid runtime that aggregates statistics synchronously in the kernel but evaluates properties and performs repairs asynchronously in user space.
We introduce a declarative DSL, \emph{\langfull{}} (\lang{}), to specify \name{}s and give the runtime enough information to reduce overhead (\Cref{sec:systems-support}).
Explicit triggers in \lang{} decouple measurement from property evaluation: for instance, the \name in \Cref{fig:lavd-timeline} records every thread wakeup but evaluates its property only every few seconds.

We evaluate \name{}s on specialized policies, LLM-based tuners, and conventional heuristics across several Linux subsystems (\Cref{sec:eval}).
For an LLM-evolved LAVD scheduler, \name{}s prevent up to 2405$\times$ regressions in p99 wakeup latency while preserving up to 9.6$\times$ specialization gains.
For TuxBot~\cite{tuxbot-sosp26}, \name{}s eliminate 82--94\% of the tail-latency regression caused by exploring poor configurations during online tuning.
For a learned flow classifier, they reduce p99 flow completion time by 15$\times$ upon a workload change.
\Name{}s also improve long-established Linux heuristics: they can provide speed-ups of up to 12\% by tuning PELT's decay factor, improve performance on HDDs (by up to 24$\times$) and NVMe devices (by up to 5\%) by adapting block I/O plug sizes, and prevent OOM kills caused by zswap under memory pressure.
Finally, we show that \name{}s are reusable across policy implementations, workloads, and hardware, while imposing low and controllable overheads.

%% file: sections/challenges.tex
\section{Challenges}
\label{sec:challenges}

Specialized policies exploit workload and environment
characteristics that may not hold during deployment.
The diversity of operating conditions makes exhaustive
testing or analysis infeasible~\cite{metaopt-nsdi24,metaease-nsdi26}.
Robust training techniques~\cite{canopy-eurosys26,ouroboros-mlsys23,galileo-nsdi26}
can improve performance across a broader range of conditions
but may sacrifice gains in the target setting.
Runtime monitoring and repair complement these approaches
by allowing developers to specialize policies for narrower
conditions than the OS must accommodate, while enabling
the OS to detect and mitigate regressions as conditions change.

A straightforward approach would be to monitor application performance and revert to a general-purpose policy when it degrades.
Indeed, this would address the regression in \Cref{fig:lavd-timeline}, where wakeup latencies increase at \(t=300\)\,s.
However, such an intervention can sacrifice the benefits of specialization due to key unresolved questions:
How can the OS determine whether the specialized policy is responsible for a regression,  whether an alternative will perform better, and how frequently to monitor the policy without eroding the gains of specialization?
We examine these questions through experiments with LLM-evolved schedulers and an LLM-based kernel configuration tuner, deriving requirements for effective \name{}s.

\subsection{End-to-End Metrics are Insufficient for Intervention}
\label{sec:challenges:end-to-end}

End-to-end application metrics reflect the behavior of multiple kernel subsystems, making it difficult to attribute a regression to a particular policy.
Reverting a specialized policy when the root cause of the regression lies elsewhere can sacrifice the benefits of specialization without addressing the regression.

To illustrate, we use LAVD,
which prioritizes latency-sensitive tasks using a latency-criticality
score derived from each task's execution and sleep history.
As in \Cref{fig:lavd-timeline}, we use
ShinkaEvolve~\cite{shinka-arxiv25} to specialize the scoring
function, this time for memcached, leaving the rest of the
scheduler unchanged.

\begin{figure}[t]
  \centering
  \includegraphics[width=0.9\columnwidth]{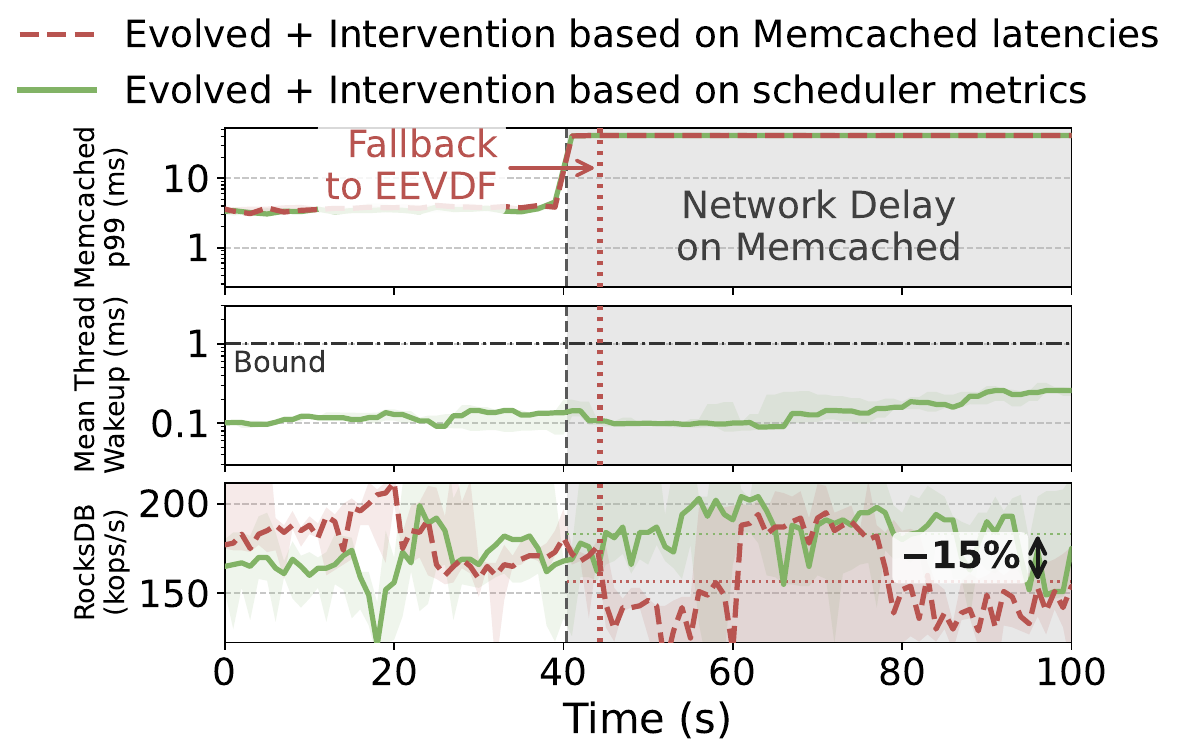}
  \caption{\textbf{End-to-end metrics can misattribute performance regressions.} For an LLM-evolved LAVD scheduler, a network fault (shaded region) increases memcached's latency (top). Monitoring application metrics causes a fallback to EEVDF, reducing RocksDB throughput (bottom) by 15\% without improving memcached's latency. Monitoring thread wakeup latencies avoids this fallback.}
  \label{fig:motivation:end-to-end}
\end{figure}

In \Cref{fig:motivation:end-to-end}, we run memcached at
60k\,QPS alongside RocksDB.
We inject a network fault by delaying 2\% of memcached
response packets, increasing its p99 read latency
from 3\,ms to 41\,ms.
An intervention based on read latency triggers a fallback
to EEVDF, which preempts RocksDB threads in favor of
memcached threads.
This leaves memcached's tail latency unchanged, as it is
dominated by network delay, but reduces RocksDB's mean
throughput by 15\% relative to retaining the evolved scheduler.
In contrast, monitoring thread wakeup latencies (``scheduler
metrics'' in \Cref{fig:motivation:end-to-end}) reveals that
the evolved scheduler dispatches threads promptly despite
the network fault, avoiding an unnecessary fallback.

\subsection{Na\"ive Corrective Actions Can Hurt Performance}
\label{sec:challenges:repair}

\begin{figure}[t]
  \centering
  \includegraphics[width=0.8\columnwidth]{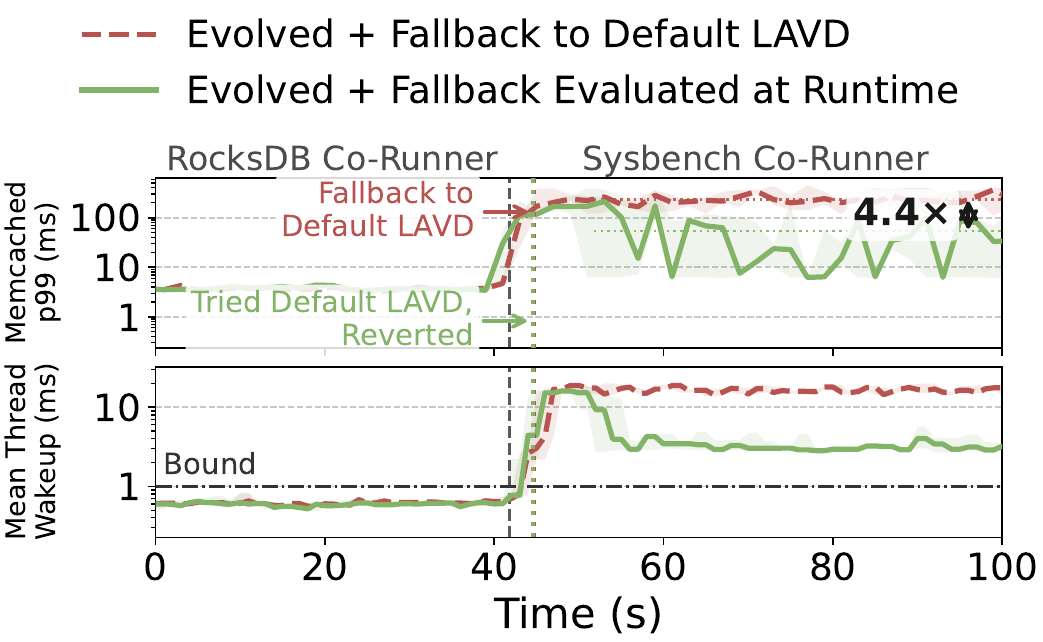}
  \caption{\textbf{Na\"ive fallbacks can exacerbate regressions.} For an LLM-evolved LAVD scheduler, memcached's p99 latency (top) increases when co-runner switches at 42\,s. Unconditional fallback to default LAVD worsens performance, whereas evaluating this fallback reveals its ineffectiveness and restores the evolved scheduler.}
  \label{fig:motivation:repair}
\end{figure}

Even when a regression is correctly attributed to a specialized policy, falling back to a trusted default may not improve performance. For instance, consider the LLM-evolved LAVD
scheduler for memcached from \Cref{sec:challenges:end-to-end}. When we
replace RocksDB with sysbench as the co-runner at $t=42$\,s, memcached's
read latency spikes (\Cref{fig:motivation:repair}). Switching to default
LAVD helped in \Cref{fig:lavd-timeline}, but here it makes the regression
worse: memcached's p99 read latency with default LAVD is $4.4\times$
as high as when we retain the evolved scheduler.

We note that the signal that prompts a \name to
repair can also tell if it should keep the repair. In our
experiment, thread wakeup latency rises further after switching to
default LAVD at $t \approx 45$\,s. A \name tracking this signal
would therefore reject the fallback and restore the evolved scheduler.

\begin{figure}[t]
  \centering
  \includegraphics[width=0.9\columnwidth]{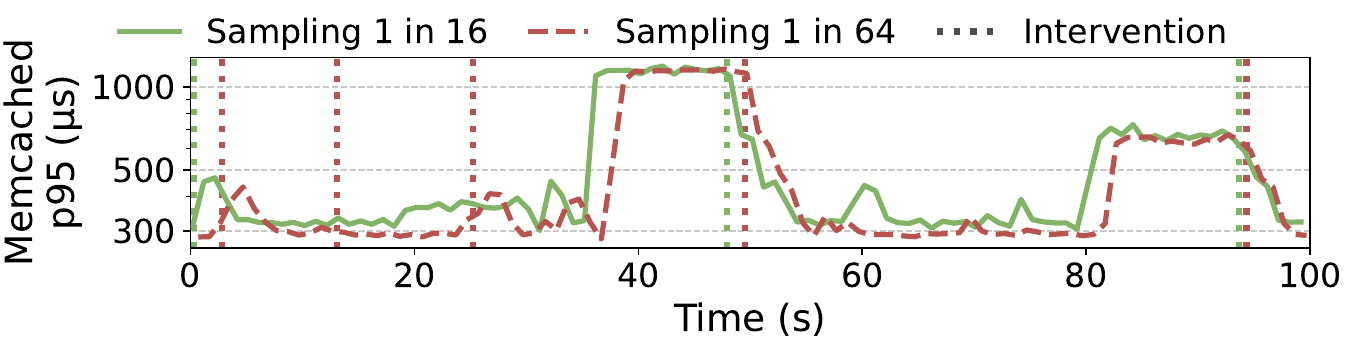}
  \caption{\textbf{Higher monitoring fidelity can cost application performance.} Memcached's p95 latency under TuxBot at two packet sampling rates. Higher sampling rate detects major regressions (dotted) sooner at times, but more sampling incurs greater overhead.}
  \label{fig:motivation:sampling}
\end{figure}

\subsection{Monitoring Overhead Can Offset Improvements}
\label{sec:challenges:monitoring}

Monitoring fine-grained kernel metrics often requires instrumenting frequently executed kernel operations.
While more frequent sampling can detect regressions sooner, it also imposes overhead even when the policy is performing well.

In the preceding LAVD examples, collecting statistics at every scheduler tick sufficed and had negligible monitoring overhead.
Therefore, to illustrate this tradeoff, we consider tuning Linux's busy polling duration and scheduler slice length using TuxBot~\cite{tuxbot-sosp26}, an LLM-based online tuner.
Detecting misbehavior here requires collecting per-packet latencies on the critical network receive path, making monitoring overhead a greater concern.
We compare sampling one in 16 packets with sampling one in 64.
As \Cref{fig:motivation:sampling} shows, the higher sampling rate detects regressions at comparable times (or sooner) but increases latency even in the absence of regressions: during the first few seconds, when both executions use the same configuration, the increased sampling rate raises memcached's p95 latency from $\sim$300\,$\mu$s to 330\,$\mu$s.
Thus, the benefit of detecting regressions sooner must be weighed against monitoring cost.

%% file: sections/perfguards.tex
\section{\Name{}s: Definition and Requirements}
\label{sec:guardrails}

These examples show the need to assess both the behavior of an individual OS policy and the effectiveness of corrective actions.
We capture these two in the {\bf \name abstraction}.

\subsection{Definition}
\label{sec:guardrails:definition}

A \name monitors a \emph{target policy} \(\policy\) against its \emph{performance objective}.
The objective specifies what the policy's decisions should achieve, independent of how it makes those decisions.
Examples include promptly dispatching latency-sensitive threads, accurately estimating resource demand, and minimizing packet processing delays.

A policy's objective captures its contribution to a broader end-to-end objective.
For example, dispatching latency-sensitive threads promptly
helps an application meet its response time target.
Whether the application meets that target also depends on
other OS policies, such as those governing network and disk I/O.

\begin{figure}[t]
    \centering
    \includegraphics[width=0.9\linewidth]{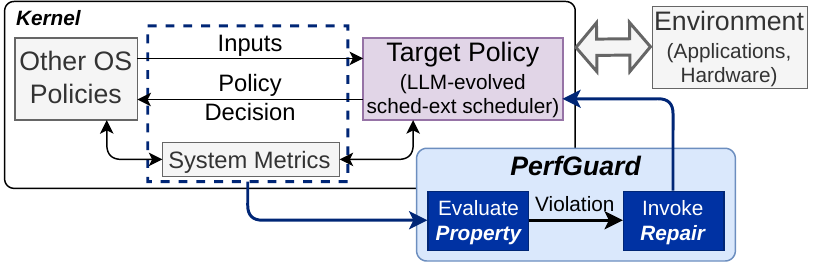}
    \caption{\textbf{Illustration of a \name.}}
    \label{fig:guardrails:overview}
\end{figure}

We define a \name for a policy \(\policy\) as the tuple \(\guardrail=(\policy,\property,\repair)\), with two components (illustrated in \Cref{fig:guardrails:overview}).

\concisepara{Property.}
To assess whether the target policy is meeting its objective,
the \name evaluates a property \(\property\), which is a condition over OS-visible \emph{signals}.
These signals may include the policy's inputs, its decisions,
and the observable effects of those decisions.
For example, the \name in \Cref{fig:lavd-timeline} assesses
the responsiveness of the evolved LAVD scheduler.

\concisepara{Repair.}
When the \name detects a property violation, it \emph{fires}
and invokes the repair \(\repair\).
Many OS policies admit multiple configurations through alternative
parameter settings or implementations.
The repair specifies which alternatives to explore at run time
and how to evaluate their effects, retaining the original
policy if none improves performance.
For example, the LAVD \name compares the evolved and default
schedulers and retains the more responsive one.

\concisepara{Scope.}
\Name{}s are complementary to policy synthesis: they mitigate regressions by choosing from available repairs.
Persistent violations can prompt developers or LLM agents to synthesize a new specialized policy, while \name{}s limit performance regressions in the interim (\Cref{sec:eval:beyond}).

\subsection{Key Requirements}
\label{sec:guardrails:requirements}

The challenges in \Cref{sec:challenges} translate into three
requirements.

\concisepara{R1: Accurate detection.}
A \name must detect target policy actions that would violate the system's performance objective even if all other policies behave correctly.
Also, a regression caused solely by another policy shouldn't trigger a repair.

\concisepara{R2: Non-degrading repair.}
A repair should seek to restore the target policy's intended behavior.
Assuming the workload remains stationary during repair, the final retained configuration must perform at least as well end-to-end as the one that triggered the \name.
The repair must terminate even if no configuration restores the system objective.

\concisepara{R3: Low and controllable monitoring overhead.}
The runtime must keep the cost of collecting signals and evaluating properties low enough to preserve the gains of specialization.
It must also allow designers to trade off monitoring overhead against the timeliness and accuracy of detection.

\Cref{sec:design} develops design principles for accurate detection (\req{R1}) and non-degrading repair (\req{R2}) and \Cref{sec:systems-support} describes the systems support for low-overhead monitoring (\req{R3}).

%% file: sections/design.tex
\section{Design Principles for \Name{}s}
\label{sec:design}

The central challenge in designing a \name is to isolate the behavior of an individual OS policy while retaining enough information to assess the impact on application performance.
End-to-end latency, for instance, reflects delays across the stack and can incorrectly implicate well-behaved policies (\Cref{sec:challenges:end-to-end}).
Conversely, policy-local metrics may not reflect application performance: reducing busy-polling time, for example, frees CPU cycles but can increase overall delays.

Our approach is to identify a function of one or more
kernel-visible signals that serves as a proxy for the
target policy's objective.
We call this function a \textbf{witness}.
We use the same witness in two ways: we check its value against a threshold to decide when to intervene (\req{R1}), and compare its values across candidate repairs to decide whether to retain a repair (\req{R2}).
This allows \name{}s to assess and adjust the target policy without first diagnosing every other policy in the system.

\input{sections/examples}

\subsection{Designing \Name Properties}
\label{sec:design:detection}

An ideal witness must capture \textit{how well the target policy meets its objective} while remaining indicative of end-to-end performance.
We use two criteria to assess witnesses:
(1) \textbf{Attribution}: for a fixed input and action of the target policy, its witness value should be independent of actions from other policies.
(2) \textbf{Correlation}: when other policies meet their objectives, improving the witness should not worsen end-to-end performance, and executions with the same witness value should agree on whether the system objective is met.

Together, these criteria suffice for accurate detection (\Cref{sec:design:formalism}): while Correlation makes comparison of the witness against a threshold sufficient, Attribution ensures that this check remains sufficient even when other policies misbehave.
Since kernel interactions can make these criteria difficult to satisfy universally, we use them to guide witness selection.
Empirical testing can then be used to assess candidate witnesses and determine appropriate thresholds.

\subsubsection{Choosing a Witness}

Using examples of three OS policies (\Cref{tab:examples}), we illustrate how Attribution and Correlation guide witness selection.

\concisepara{Witness for an LLM-evolved LAVD scheduler.}
LAVD is a sched-ext~\cite{sched-ext} scheduler that prioritizes threads using a latency-criticality score.
Underestimating a thread's criticality may delay its execution in favor of less latency-sensitive threads.
We can detect the consequences of such decisions without
knowing what score the thread should have received, by
measuring how long it waits for CPU after waking.

For the workload in \Cref{fig:lavd-timeline}, we focus on
threads waking after a period of inactivity (cold wakeups).
Our witness measures the fraction of monitored threads
that spend at most 30\% of their runnable time waiting
for CPU after such wakeups.
The \name requires this fraction to be at least 80\%.

To test Attribution, one can vary the behavior of
another subsystem and examine whether the witness changes
for the same scheduling inputs/decisions.
For example, the network delay in
\Cref{sec:challenges:end-to-end} inflates request latency
but doesn't directly affect how long a thread waits for
CPU after waking.

To test Correlation, one can evaluate witness values and
application performance under conditions where other
policies do not misbehave (e.g., underloaded settings).
Promptly dispatching more threads generally accompanies
better performance, supporting Correlation; observing
worse performance would have violated Correlation.
These experiments also help identify an empirical threshold
separating acceptable and poor performance (e.g., the 80\% bound above).

\concisepara{Witness for PELT: the need for Attribution.}
For policies that make estimates, a natural witness is estimation accuracy; however, inaccurately chosen metrics can violate Attribution.
Consider Linux's per-entity load tracker (PELT), which estimates a thread's \emph{running time} (time spent on CPU) and \emph{runnable time} (time spent running or waiting for CPU) to inform load balancing, scheduling, and power scaling.
Suppose PELT predicts that a thread will run for 6\,ms in a 10\,ms interval.
The accuracy of this \textit{running-time} estimate is contingent on
the scheduler granting the thread 6\,ms of CPU time.
Thus, scheduler decisions can influence our assessment of PELT's accuracy.
In contrast, a thread ready to run throughout the interval
has 10\,ms of runnable time, regardless of its CPU allocation.
\textit{Runnable-time accuracy} is thus a better witness: it isolates
PELT's accuracy from CPU allocation decisions and better reflects
its objective of estimating CPU demand.
We evaluate both witnesses in \Cref{sec:eval:pelt}.

\concisepara{Witness for network busy polling: the need for correlation.}
For a policy choosing the busy poll interval, a candidate witness is to measure how long a CPU spent polling, in essence, measuring the CPU efficiency.
However, improving this witness (reducing the time spent polling) can cause a thread to miss an arriving packet and wait for an interrupt, increasing request latency.
Thus, the witness can improve while application performance worsens, violating Correlation.
For the tuner in \Cref{sec:challenges:monitoring}, we instead measure the latency from packet arrival to application delivery, encompassing both network processing and associated scheduling delays.
This directly captures the policy's objective of reducing application latency by minimizing packet receive delays.

\subsubsection{Guarantees for Detection}
\label{sec:design:formalism}

We show that Attribution and Correlation suffice for
accurate fault detection, even when multiple policies
misbehave simultaneously. To determine whether the target policy is at fault, we ask:
\emph{Would the same action, given the same input, have
violated the system objective even if all other policies
had met their objectives?}
We introduce a simple system model to formalize this
notion of fault.

\concisepara{System model.}
Consider an execution \(e\) in which the target policy
\(\policy\) receives input \(I(e)\) and takes action \(a(e)\).
Let \(\metric(e)\) denote the resulting end-to-end performance
and \(\objective \equiv \metric(e) > \metricthreshold\) the
system's performance objective.
We assume higher values of \(\metric\) are preferable
(e.g., we negate latency).

The witness function \(\witness{\policy}\) computes
\(\witnessval(e) = \witness{\policy}(e)\) using only the
kernel-visible signals available by the time of the check.
We consider properties of the form
\(\property \equiv \witnessval(e) > \witnessthreshold\),
where higher witness values indicate better policy performance.
The \name thus fires when
\(\witnessval(e) \leq \witnessthreshold\).

\concisepara{Faulty policy action.}
The system contract \(\contract\)
requires all policies other than \(\policy\) to meet their
objectives.
We write \(e \models \contract\) when the contract holds in
execution \(e\).
We assume that if all policies meet their objectives, the
system meets \(\objective\).

An action of \(\policy\) is \emph{faulty} for a given input if
the same input-action pair occurs in an execution satisfying
\(\contract\) but violating \(\objective\).
We assume that every input-action pair we consider occurs in
some execution satisfying \(\contract\).

\concisepara{Correlation.}
Consider first executions in which all other policies meet
their objectives.
We require that a higher witness value imply no worse
end-to-end performance:
\begin{equation}
\label{eq:correlation}
\forall e,e'\models\contract:\;
\witnessval(e) > \witnessval(e') \;\Rightarrow\;
\metric(e) \geq \metric(e').
\end{equation}
This condition orders executions with distinct witness values
but says nothing about ties.
If two executions have the same witness value and only one
meets \(\objective\), no threshold can distinguish them.
We therefore also require that
\begin{equation}
\label{eq:correlation-tie}
\forall e,e'\models\contract:\;
\witnessval(e) = \witnessval(e') \;\Rightarrow\;
\big(\metric(e) > \metricthreshold \Leftrightarrow
\metric(e') > \metricthreshold\big).
\end{equation}
Together, these conditions ensure that every faulty action
has a lower witness value than every non-faulty action under
\(\contract\), allowing a single threshold to distinguish
the two.

\concisepara{Attribution.}
We ask if we can use the same threshold when other policies misbehave. This requires that, for a given input and action of
\(\policy\), the witness value be independent of how other
policies behave:
\begin{equation}
\label{eq:attribution}
\forall e,e':\;
(I(e)=I(e') \wedge a(e)=a(e'))
\Rightarrow \witnessval(e)=\witnessval(e').
\end{equation}

\input{sections/thm-detection}

\noindent\textit{Sketch.}
Under \(\contract\), Correlation ensures that a single
threshold separates faulty from non-faulty actions.
Attribution ensures that the same threshold applies even
when other policies misbehave.
Thus, the \name can answer the counterfactual question
above without reproducing the execution or diagnosing
other policies at run time.
\Cref{sec:appendix:proofs} presents the proof.

\subsection{Designing \Name Repairs}
\label{sec:design:repair}

While detection requires determining whether a policy meets
its objective, repair requires choosing an appropriate configuration
that does not worsen end-to-end performance.
For example, in \Cref{sec:challenges:repair}, both the evolved
and default LAVD schedulers violate the responsiveness
property, but switching to default LAVD increases wakeup delays further.
Comparing witness values allows the \name to distinguish
between these configurations and retain the more responsive
one.

We exploit this insight in \textbf{witness-guided local repair}.
The \name designer specifies a finite set \(\repairset\) of
\emph{local repairs}, each of which either adjusts a parameter
of \(\policy\) or replaces its implementation.
Keeping repairs local allows operators to control how a
\name may modify its target policy without granting it
authority over unrelated policies; thus, enabling a modular design.
All candidates in \(\repairset\) must lend to the same witness function
\(\witness{\policy}\) so that the \name can compare
their effects on the current workload.

The \name applies a candidate repair and evaluates it
at run time, since relying solely on predicted effects can
exacerbate regressions (as we show with PELT in \Cref{sec:eval:pelt}).

\concisepara{When to retain a repair.}
Let \(w_0 \leq \witnessthreshold\) be the witness value that triggered the repair.
The \name applies a candidate \(\policy_r\in\repairset\) and measures its witness value \(w_r\).
It retains the first candidate that satisfies the property or improves on the original configuration by more than a noise margin \(\varepsilon > 0\):
\begin{equation}
\label{eq:repair-acceptance}
w_r > \witnessthreshold \quad\lor\quad w_r > w_0 + \varepsilon.
\end{equation}
If the search ends without finding such a candidate, the \name restores \(\policy\).

Which candidates the \name evaluates, and in what
order, depends on the structure of the repair set.
We offer two repair search strategies: \emph{iterative search} over unordered candidates (e.g., alternative implementations) and \emph{hill climbing} over ordered candidates (e.g., settings of a policy parameter).
Both strategies reuse previously measured witness values. If no candidate meets the acceptance criterion, the search stops when it has no new candidates to try.
\Cref{alg:repair} presents the pseudocode for both strategies.

\concisepara{Repair guarantee.}
Trying a candidate can temporarily degrade performance.
The following result bounds the number of candidate evaluations and relates the performance of the configuration ultimately retained to that of the original policy.

\input{sections/thm-repair}

\noindent\textit{Sketch.}
Since either condition in \Cref{eq:repair-acceptance}
requires an improvement in the witness, Correlation ensures
that a retained candidate cannot worsen end-to-end
performance under \(\contract\).
Thus, the \name can explore repairs without knowing
in advance which, if any, will work.
 \Cref{sec:appendix:proofs} presents the proof.

\label{sec:design:multi-witness}

\concisepara{Multiple objectives.}
When a policy must meet multiple objectives, such as
allocation yield and latency in memory compaction
(presented in \Cref{sec:eval:beyond} in detail), a \name can associate a witness
with each and fire whenever any violates its bound.
A repair then seeks a Pareto improvement: it must improve
at least one witness without worsening any other.
Our formal guarantees apply to single-witness \name{}s.

%% file: sections/examples.tex
\begin{table*}[t]
\centering
\scriptsize
\label{tab:examples}
\begin{tabular}{@{}>{\raggedright\arraybackslash}p{0.10\textwidth}
                >{\raggedright\arraybackslash}p{0.13\textwidth}
                >{\raggedright\arraybackslash}p{0.4\textwidth}
                >{\raggedright\arraybackslash}p{0.295\textwidth}@{}}
\toprule
\textbf{Policy} & \textbf{Objective} & \textbf{Candidate Witnesses} & \textbf{Candidate Repairs} \\
\midrule
LLM-evolved LAVD scheduler
  & Promptly dispatch latency-sensitive threads
  & \textbf{Good:} Fraction of cold-wake threads waiting \(\leq\)30\% of their runnable time. \newline
    \textbf{Bad:} Application tail latency. \emph{Not attributable: also inflated by, e.g., network delays (\Cref{sec:challenges:end-to-end}).}
  & \textbf{Good:} Switch between evolved and stock LAVD; keep the one with the better witness. \newline
    \textbf{Bad:} Unconditionally fall back to default LAVD (\Cref{sec:challenges:repair}). \\
\addlinespace
PELT load tracking
  & Accurately estimate each thread's load demand
  & \textbf{Good:} Accuracy of the estimated runnable (running + waiting) time. \newline
    \textbf{Bad:} Accuracy of the estimated running time. \emph{Not attributable: also depends on scheduler's subsequent decisions.}
  & \textbf{Good:} Hill climb over PELT's decay factor while the witness improves. \newline
    \textbf{Bad:} Set the decay factor predicted best by a counterfactual model. \\
\addlinespace
Network busy polling (tuned by TuxBot~\cite{tuxbot-sosp26})
  & Reduce receive latency for packets
  & \textbf{Good:} Time from packet arrival to application delivery (p95). \newline
    \textbf{Bad:} CPU time spent busy polling. \emph{Not correlated: less polling frees CPU, but too little polling can increase the latency.}
  & \textbf{Good:} Hill climb over busy-poll duration and base slice while the witness improves. \newline
    \textbf{Bad:} Disable busy polling. \\
\bottomrule
\end{tabular}
\caption{\textbf{Example \name{}s} with good and bad candidate witnesses and repairs. Each example is empirically evaluated in \Cref{sec:eval}.}
\end{table*}

%% file: sections/thm-detection.tex
\begin{restatable}[Sufficient conditions for accurate fault detection]{theorem}{thmdetection}
\label{thm:detection}
Suppose the witness satisfies Attribution and Correlation.
Consider executions satisfying \(\contract\), among which
some meet \(\objective\) and others violate it.
Let \(\witnessthreshold^\star\) be the highest witness value
among the violating executions (assuming max. exists):
\[
  \witnessthreshold^\star =
  \max\{ \witnessval(e') \mid e' \models \contract
                             \land \neg\objective \}.
\]
Then, in \emph{any} execution \(e\), including those in which
\(\contract\) does not hold, a \name with property
\(\property \equiv \witnessval(e) > \witnessthreshold^\star\)
fires if and only if the target policy's action is faulty.
Moreover, \(\witnessthreshold^\star\) is the smallest threshold
that detects every faulty action.
\end{restatable}

%% file: sections/thm-repair.tex
\begin{restatable}[Eventual non-degradation]{theorem}{thmrepair}
\label{thm:repair}
Suppose the input to \(\policy\) remains fixed during repair and each config. acts deterministically on the input.
Assume that all candidates preserve \(\witness{\policy}\) and that Attribution and Correlation hold across configs.
Even if other policies violate \(\contract\) during repair, \(\repair\) terminates after at most \(|\repairset|\) candidate evaluations and returns a policy whose end-to-end performance under \(\contract\) is no worse than \(\policy\)'s.
\end{restatable}

%% file: sections/systems.tex
\section{Systems Support for \Name{}s}
\label{sec:systems-support}

While a \name may need to observe every event to avoid missing performance regressions; unlike correctness violations, it need not evaluate the property or react to violations immediately.
We exploit this distinction to keep monitoring overhead low (\req{R3}) by \textit{decoupling the measurement granularity from evaluation frequency.}
We realize this principle through a hybrid runtime that combines lightweight
in-kernel measurement with flexible, asynchronous evaluation and recovery
in user space (\Cref{sec:systems-support:runtime}).
The \langfull{} (\lang{}) allows designers to control measurement granularity and evaluation frequency independently (\Cref{sec:systems-support:language}).

\subsection{A Hybrid \Name Runtime}
\label{sec:systems-support:runtime}

\concisepara{Division of labor between kernel and user space.}
While certain measurements must be collected on the kernel's critical path
(e.g., during context switches), synchronously computing witnesses
can substantially stall application threads: by up to 3.8$\times$
compared to asynchronous computation (\Cref{sec:eval:overhead}).
We therefore defer these computations to an asynchronous \name daemon.
Implementing the daemon in the kernel, however, limits support for
user-defined recovery actions (e.g., loading alternative schedulers or
modifying configurations via sysfs and debugfs) and exposes the kernel
to faults in user-defined logic.
We thus use eBPF programs to collect and maintain statistics in the kernel
and a user-space daemon to compute witnesses, evaluate properties,
and invoke repairs.

\begin{figure}[t]
  \centering
  \includegraphics[width=0.9\columnwidth]{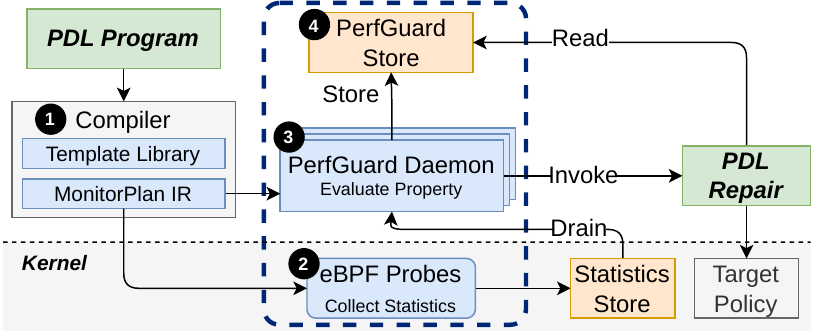}
  \caption{\textbf{Architecture of the \name runtime.}}
  \label{fig:system-architecture}
\end{figure}

\concisepara{Decoupling measurement and evaluation granularity.}
For a split kernel- and user-space runtime, the question is: how frequently should the daemon retrieve measurements from the kernel?
Fine-grained retrieval incurs frequent transfer costs (\Cref{sec:eval:overhead}), while aggregation over long intervals can mask short-lived variations in policy behavior.
We therefore decouple measurement and evaluation granularity:
kernel maintains separate summaries for each \emph{sampling window}, and the daemon retrieves them in a batch at each property evaluation.
For example, the LAVD \name (\Cref{tab:examples}) maintains per-thread CPU time and wakeup delay statistics over 2\,s windows. Every 6\,s, the daemon retrieves three summaries per thread and computes the witness for each window.
This preserves temporal resolution required for accurate property evaluation, while keeping monitoring overheads controllable: designers can specify their sampling and evaluation periods.

\concisepara{Runtime architecture\footnote{We used coding agents to assist with implementing the runtime and compiler. The authors reviewed all AI-generated code.}.}
Using the above ideas, we design a hybrid kernel- and user-space \name runtime.
The compiler (\circled{1} in \Cref{fig:system-architecture}) translates a \lang{} program into a \texttt{MonitorPlan} specifying the required statistics, sampling windows, evaluation triggers, and repairs.
It instantiates eBPF probes (\circled{2}) from templates for common kernel objects  (e.g., tasks and runqueues).
The runtime attaches these probes to the corresponding kprobes or tracepoints (\circled{2}), alongside any custom eBPF probes supplied by the designer.
At each evaluation, the daemon (\circled{3}) retrieves summaries from kernel maps (the
\emph{statistics store}) and combines them with existing kernel statistics (from
\texttt{procfs} and \texttt{sysfs}) in the \name store (\circled{4}).
Both property evaluation and repair operate on this store, with the latter using subsequent measurements to compare candidate repairs.

Probe templates specify where to attach a probe and how to
access the fields it needs. If a kernel version changes a
field or an attachment point, updating the template suffices
as long as the statistic retains its meaning.

\subsection{\lang{}: A Language for \Name{}s}
\label{sec:systems-support:language}

\lang{} allows expressing \name{}s in terms of
the witnesses, properties, and repairs introduced in
\Cref{sec:design}, while controlling the tradeoff between
monitoring overhead and fidelity.
The key to supporting both is to make the scope, granularity,
and timing of observations explicit in the language.
The compiler uses this information to determine which
statistics to collect and summarize in the kernel, relieving
designers of the need to implement instrumentation for
each new \name.

\noindent\begin{minipage}{\columnwidth}
\begin{dslbox}[title={Listing~\theguardcount: LAVD responsiveness}, glabel=lst:lavd]
for LAVD
when periodic(6s) sampling 2s
witness responsiveness =
    frac($\forall$ p $\in$ tasks(schbench) :
        read[tid](p, $\Delta$(cold_delay)) /
         (read[tid](p, $\Delta$(cold_delay))
          + read[tid](p, $\Delta$(cpu_time))) <= 0.3)
check responsiveness >= 0.8
action Iterative({evolved, stock}) holdoff 10s
\end{dslbox}
\end{minipage}

\concisepara{Expressing a \name.}
\Cref{lst:lavd} expresses the LAVD \name from
\Cref{sec:design:detection} in \lang{}.
The \texttt{witness} clause defines \texttt{responsiveness}
as discussed in \Cref{sec:design:detection}.
The \texttt{check} clause requires this fraction to be >80\% in each sampling window.
On a violation, the \name tries the alternative scheduler, evaluating it using the same witness.
\Cref{sec:appendix:grammar} presents the \lang{} grammar.

\concisepara{Constructing witnesses.}
The LAVD witness combines a thread's CPU time, an existing
kernel field, with its cold-wakeup delay, collected by a
custom eBPF probe.
The domain \texttt{tasks(schbench)} restricts monitoring to
the application's threads, and \texttt{read[tid]} groups
observations by thread ID.
The window operator \(\Delta\) extracts the CPU time and
cold-wakeup delay accumulated in each window.
The daemon uses these values to compute each thread's wait
share and the fraction of threads meeting the bound.

\concisepara{Controlling monitoring overhead and fidelity.}
The \texttt{when} clause separates the sampling window
(\texttt{sampling} \(w\)) from the evaluation period
(\texttt{periodic}(\(d\))).
Shorter windows preserve more detail but require storing
and transferring more summaries.
Longer evaluation periods reduce daemon invocations but
can delay detection.
Designers can also trigger checks on each invocation of a
kernel function using \texttt{on\_call}(\(f\)) or defer
monitoring with \texttt{waitfor} until a specified duration
elapses or a designated kernel function is first invoked.

\concisepara{Witness-guided repair.}
The \texttt{action} clause specifies the candidate
configurations and search strategy (\Cref{sec:design:repair}).
\lang{} infers the direction of improvement from
\texttt{check}.
For example, the LAVD repair favors the scheduler with
a higher fraction of threads meeting the wait bound.
For multiple witnesses, the repair seeks a Pareto
improvement (\Cref{sec:design:multi-witness}).
Thus, \lang{} enforces witness preservation by construction,
eliminating the need for a separate repair metric.
An optional \texttt{holdoff} specifies how long to wait
between repairs.

%% file: sections/evaluation.tex
\section{Evaluation}
\label{sec:eval}

\label{sec:eval:overview}

We evaluate \name{}s on several Linux policies spanning the scheduling, networking, memory management, and storage subsystems. They fall into three classes:
\emph{LLM-driven} policies (an evolved scoring function for the LAVD scheduler, an LLM-based online tuner, and agent-generated patches to the compaction policy);
\emph{learned} policies (a flow-size classifier and a neural load balancer); and
\emph{conventional} kernel heuristics and knob settings: PELT, block plug sizing (from~\cite{xkernel-osdi26}), zswap, and TPP~\cite{tpp-asplos23}.
We use these case studies to study:
\begin{enumerate}[label=\textbf{Q\arabic*.}, leftmargin=*, noitemsep, topsep=0pt]
  \item[\textbf{Q1.}] Do \name{}s retain the gains of specialized policies while limiting their regressions (\req{R1}, \req{R2}; \Cref{sec:eval:specialization})?
  \item[\textbf{Q2.}] How crucial are the design principles of \Cref{sec:design} to these gains (\Cref{sec:eval:principles})?
  \item[\textbf{Q3.}] What can \name{}s do beyond falling back to a default policy (\Cref{sec:eval:beyond})?
  \item[\textbf{Q4.}] Can \name{}s be reused across policy implementations, workloads, and devices (\Cref{sec:eval:generality})?
  \item[\textbf{Q5.}] Does the design of the \name runtime keep overheads low (\req{R3}; \Cref{sec:eval:overhead})?
\end{enumerate}

\noindent{\it \textbf{Setup.}}
Unless otherwise mentioned, we execute each experiment on CloudLab nodes with 2.0GHz 8 core machines with 64GB RAM and 64GB NVMe storage, running the Linux v6.8 kernel.
\Cref{tab:eval-summary} summarizes the \name used for each policy, the largest regression it prevents, and the largest gain it retains or adds.
In each case, we calibrate the witness threshold using a controlled experiment.
Full \lang specifications are presented in \Cref{sec:appendix:guardrails}.

\input{sections/eval-summary}

\subsection{Can \Name{}s Mitigate Regressions While Retaining Specialization Gains?}
\label{sec:eval:specialization}

While \name{}s prevent significant regressions across all specialized policies we tested (see \Cref{tab:eval-summary}), we illustrate the benefits by examining an evolved LAVD scheduler~\cite{meta-lavd} and the TuxBot~\cite{tuxbot-sosp26} configuration tuner.

\subsubsection{LLM-Evolved LAVD Scheduler}
\label{sec:eval:lavd}

\begin{figure}[t]
  \centering
  \includegraphics[width=\columnwidth]{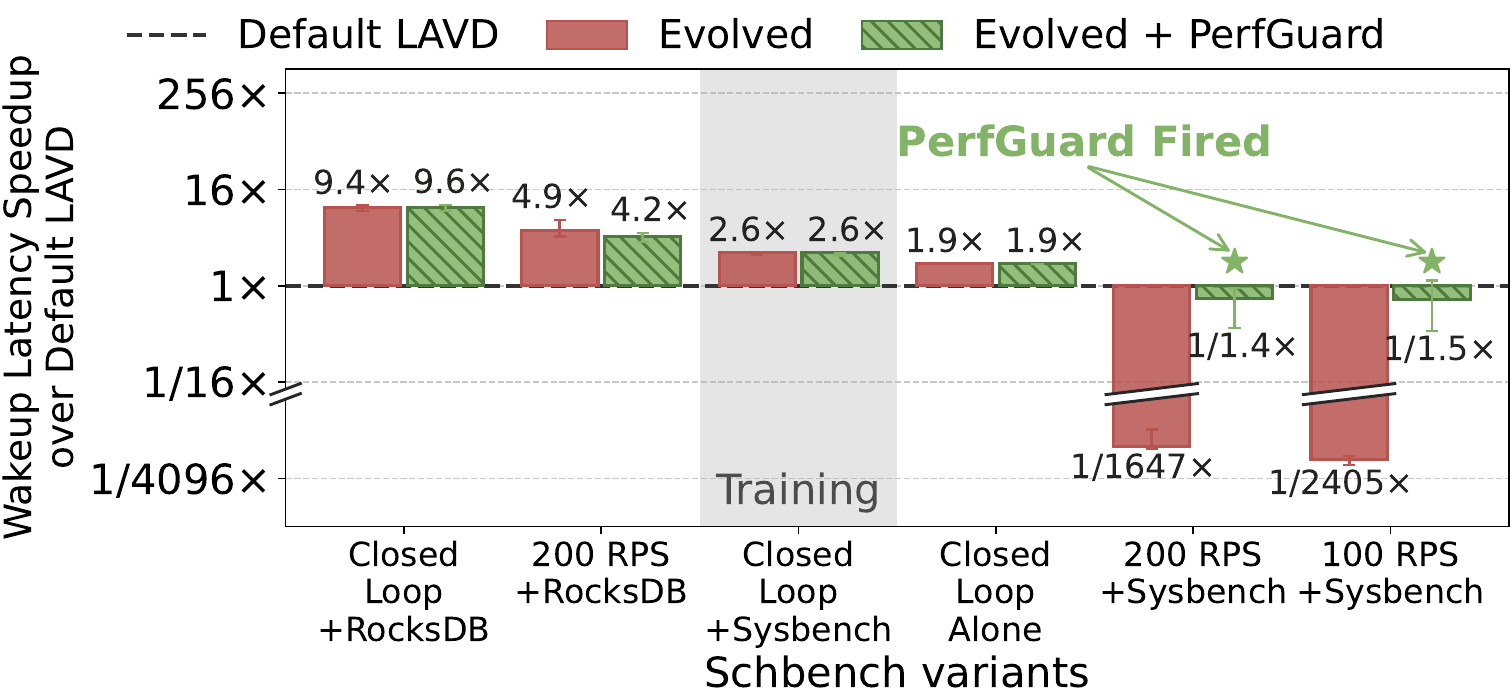}
  \caption{\textbf{\Name{}s mitigate significant regressions while keeping the evolved scheduler's benefits.} Shaded: training workload. Stars mark workloads where \name fired; for these, the guarded bar reports p99 over the portion of the run after the \name's repair.}
  \label{fig:eval-lavd}
\end{figure}

\noindent{\it \textbf{Setup.}}
We use ShinkaEvolve~\cite{shinka-arxiv25} to evolve the function that computes LAVD's latency-criticality score.
The evolution optimizes {\tt schbench}'s wakeup latency under a closed-loop configuration (i.e., the worker only gets another job after the previous one finishes), co-located with a CPU-bound sysbench job.
We then evaluate LAVD with the evolved scoring function on {\tt schbench} configurations that vary the arrival process (closed-loop vs.\ open-loop at a fixed request rate) and the co-runner (sysbench, RocksDB, etc.).
We use the \name and witness shown in \Cref{lst:lavd}.

\noindent{\it \textbf{Results.}}
\Cref{fig:eval-lavd} shows that {\it \textbf{the evolved scheduler overfits its training workload, and the \name mitigates significant regressions while retaining specialization benefits}}.
Where the evolved score helps, it reduces wakeup p99 by 1.9--9.4$\times$ over default LAVD; the \name never fires there and preserves the gains (1.9--9.6$\times$).
However, innocuous changes to the workload, such as going from a closed-loop to an open-loop {\tt schbench}, lead to 1647--2405$\times$ degradation for the evolved scheduler.
The \name fires on both workloads within 21--34\,s, and after its repair, it limits the degradation to 1.4--1.5$\times$ of default LAVD. This increase over default LAVD is largely run-to-run variance from a handful of long-tail wakeups: guarded runs observe absolute p99 latency of 0.06--0.3\,ms post-recovery, while default LAVD observes 0.07--0.1\,ms.

\begin{figure}[t]
    \centering
    \includegraphics[width=\linewidth]{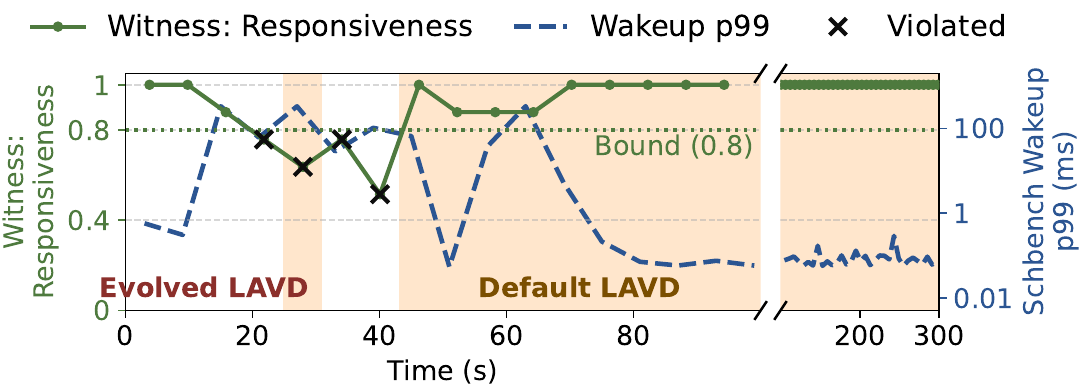}
    \caption{\textbf{\Name in action for the evolved LAVD scheduler.} Shaded: default LAVD in force. Witness (green) drives both detection and repair. Time axis is compressed after 100\,s; remaining 200\,s uses default LAVD with the witness >0.8 and no \name violation.}
    \label{fig:lavd-improvement}
\end{figure}

\noindent{\it \textbf{Deep dive: a \name in action.}}
\Cref{fig:lavd-improvement} shows a run of the workload that incurs a 2405$\times$ regression with the evolved scheduler.
With the \name, the witness violates its bound at ${\sim}$22\,s as {\tt schbench}'s wakeup p99 rises to tens of milliseconds.
The \name's \texttt{Repair} tries default LAVD but restores the evolved scheduler when the witness fails to improve (first shaded band in \Cref{fig:lavd-improvement}).
Persistent violations trigger another repair at ${\sim}$43\,s, and this time default LAVD restores the witness (fraction of threads getting low dispatch delays) to 1.
Subsequent spikes in wakeup p99 (at ${\sim}$65\,s) do not trigger repair as the witness stays good, indicating that the regression is not attributable to the scheduler.

\subsubsection{LLM-Driven Configuration Tuning: TuxBot}
\label{sec:eval:tuxbot}

\begin{figure*}[t]
  \centering
  \subfloat[During tuning: p50 and p95 of the worst tuning window]{
    \includegraphics[width=0.45\textwidth]{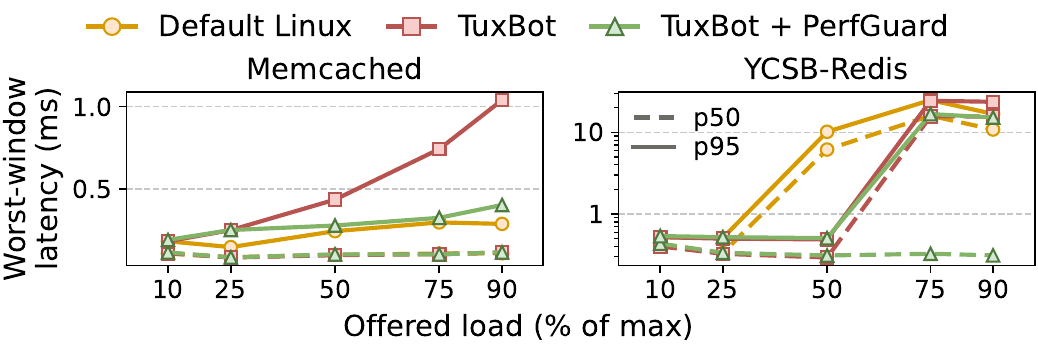}
    \label{fig:eval-tuxbot-tuning}
  }%
  \hfill
  \subfloat[After tuning: p50 and p95 with the best configuration found]{
    \includegraphics[width=0.45\textwidth]{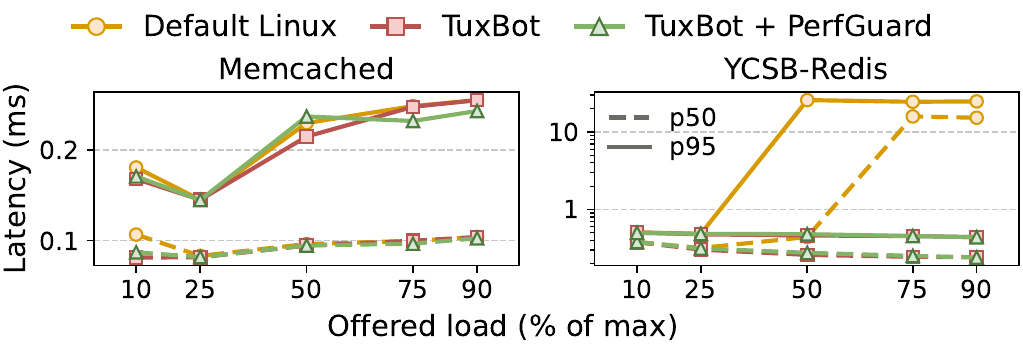}
    \label{fig:eval-tuxbot-after}
  }
  \caption{\textbf{\Name{}s limit the cost of exploration without hurting the tuned result.} Median (dashed) and tail (solid) latencies of memcached and YCSB/Redis under TuxBot, with and without the \name. Redis uses a log scale.}
  \label{fig:eval-tuxbot}
\end{figure*}

\noindent{\it \textbf{Setup.}}
TuxBot~\cite{tuxbot-sosp26} is an LLM-driven online tuner for kernel configurations: in each measurement window, it runs the workload under the current configuration, reports the observed performance to the LLM, and applies the next proposed configuration.
We use TuxBot to tune two knobs that dominate the tail latency of networked key-value stores: (1) {\tt busy\_poll}: how long a thread polls the socket before sleeping, and (2) EEVDF's {\tt base\_slice\_ns}: how long a thread can run before being preempted.
We evaluate two workloads, {\tt memcached} and Redis driven by YCSB, at offered loads from 10\% to 90\% of the maximum sustainable load.
Each run consists of 10 tuning windows followed by post-tuning windows that run the best configuration found during tuning.

As shown in \Cref{tab:eval-summary}, the \name witness is the mean time a packet waits between its arrival and its delivery to the application.
To minimize overheads, we sample this latency for one in 64 packets (\Cref{sec:challenges:monitoring}) and compute the witness every 100\,ms window (alternate values of the window also yield similar results).
As discussed in \Cref{sec:design:detection}, this witness satisfies both Attribution and Correlation.
On a violation, a {\tt Repair} hill-climbs both {\tt base\_slice\_ns} and {\tt busy\_poll}, moving in the direction that reduces the witness, and informs the LLM tuner that its configuration triggered the \name.

\noindent{\it \textbf{\Name{}s limit regressions during tuning.}}
Online tuners learn by exploring poor configurations, but on a live system, this can regress performance: \Cref{fig:eval-tuxbot-tuning} shows that over 30\,s windows, TuxBot can incur up to 3.6$\times$ worse p95 compared to Linux for {\tt memcached}.
On the other hand, \name{}s reduce this degradation at high loads by 82--94\%.
Similarly, for Redis, \Cref{fig:eval-tuxbot-tuning} shows that TuxBot's poor configurations push the worst-window median to 15\,ms (as bad as default Linux), whereas the guarded TuxBot keeps it at 0.3\,ms, ${\sim}$50$\times$ lower; its p95 is also 1.5$\times$ lower (16\,ms against 24\,ms).

\noindent{\it \textbf{\Name{}s do not compromise the final outcome.}}
\Name{}s do not just revert the LLM's poor proposals; the configuration found by guarded TuxBot is as good as the one without \name{}s (\Cref{fig:eval-tuxbot-after}).
For {\tt memcached}, the guarded configuration's p95 is within 10\% of TuxBot's at every load and even 4.7--6.1\% better at 75--90\% load.
For Redis, both find configurations that are up to 50$\times$ better than default Linux.

\subsection{Do the Design Principles Matter?}
\label{sec:eval:principles}

We present the consequence of not following the design principles for witnesses and repairs (\Cref{sec:design}) using the PELT and TuxBot case studies.
{\it \textbf{In both case studies, violating the principles leads to worse performance than using no \name.}}

\subsubsection{The PELT Load Tracker}
\label{sec:eval:pelt}

\begin{figure}[t]
  \centering
  \includegraphics[width=0.85\columnwidth]{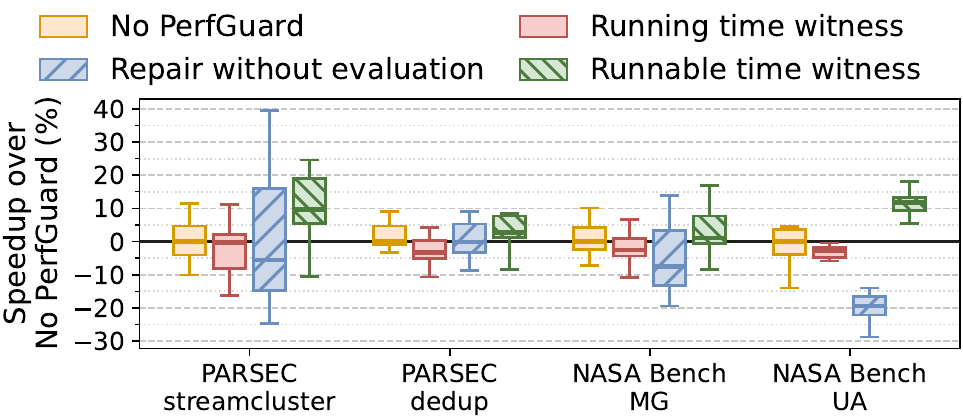}
  \caption{\textbf{Violating design principles worsens performance.} Speedup of four parallel workloads over default PELT (no \name) for three \name{}s: the correct one, poor witness, and poor repair.}
  \label{fig:eval-pelt}
\end{figure}

\begin{figure}[t]
  \centering
  \includegraphics[width=0.9\columnwidth]{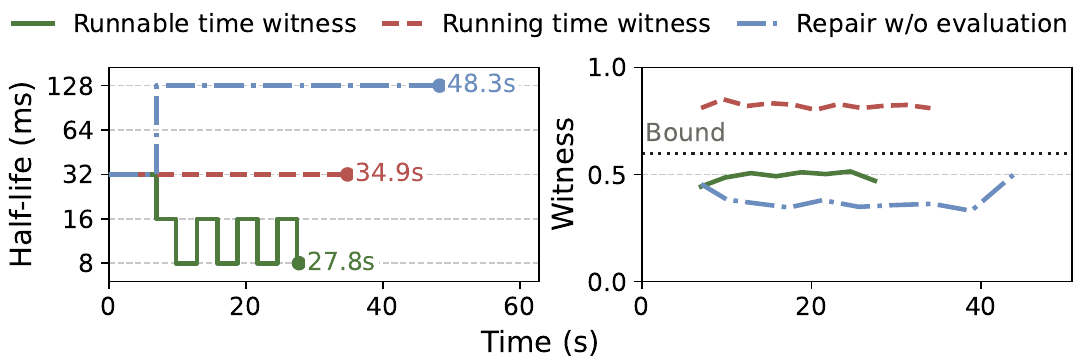}
  \caption{\textbf{A single run of the NPB UA workload for PELT \name{}s.} The chosen half-life (left) and witness value (right) for each \name. Labels show latencies (default is 33s).}
  \label{fig:eval-pelt-timeline}
\end{figure}

\noindent{\it \textbf{Setup.}}
PELT maintains exponentially decaying averages of each task's CPU utilization, runnable time, and load, using a fixed decay factor with half-life 32\,ms. These estimates are used in the CPU subsystem (\Cref{sec:design:detection}).
We evaluate whether this choice of the half-life leads to accurate estimates for four parallel workloads: streamcluster and dedup from PARSEC~\cite{parsec-pact08}, and MG and UA from NASA Parallel Benchmark~\cite{nas-ijsa91}, each with 12--20 threads.

\noindent{\it \textbf{The correct \name.}}
The \name evaluates PELT's estimation accuracy of each task's runnable time (\Cref{sec:design:detection}).
On a violation, a \texttt{Repair} hill-climbs the decay half-life, retaining a half-life only if it improves the witness.
\Cref{fig:eval-pelt} shows that {\it \textbf{the correct \name reduces median run time by 1--12\%}} across all workloads compared to default PELT.
Workloads that rely on barriers (e.g., streamcluster, UA) benefit most, as accurate estimates help the scheduler avoid stragglers.
\Cref{fig:eval-pelt-timeline} illustrates the \name in action for a single UA run:
despite persistent witness violations, the \name moves to 8--16\,ms to improve estimation accuracy.
Since the witness satisfies Correlation, even incremental witness improvements translate into performance gains without restoring the property: UA finishes 17\% faster than default.

\noindent{\it \textbf{Witness without Attribution.}}
Using PELT's \emph{running-time} estimation accuracy violates Attribution (\Cref{sec:design:detection}), as running time depends on the scheduler's subsequent decisions.
On UA, this masks estimation errors: the witness stays above its bound even as tasks wait for CPU, so the \name never fires (\Cref{fig:eval-pelt-timeline}).
Consequently, the \name incurs monitoring overhead and performs slightly worse than default Linux.

\noindent{\it \textbf{Repair without evaluation.}}
We also consider a counterfactual model that uses low-fidelity historical estimates to compute what decay factor would have resulted in accurate estimates.
Replacing witness-guided repair with this low-fidelity counterfactual model is even worse.
The model picks a 128\,ms half-life, causing the witness to drop further (from ${\sim}$0.45 to ${\sim}$0.35).
Without evaluating the repair against the actual witness, the \name cannot detect and undo this detrimental change, and the run takes 45\% longer (\Cref{fig:eval-pelt-timeline}).

\newlength{\rowunit}
\setlength{\rowunit}{0.08\textwidth}

\begin{figure*}[t]
  \centering
  \captionsetup[subfloat]{farskip=0pt}
  \begin{minipage}[t]{5.4\rowunit}
    \vspace{0pt}
    \subfloat[Request p95, 90\% load\label{fig:eval-tuxbot-ablation}]{%
      \includegraphics[width=3.2\rowunit]{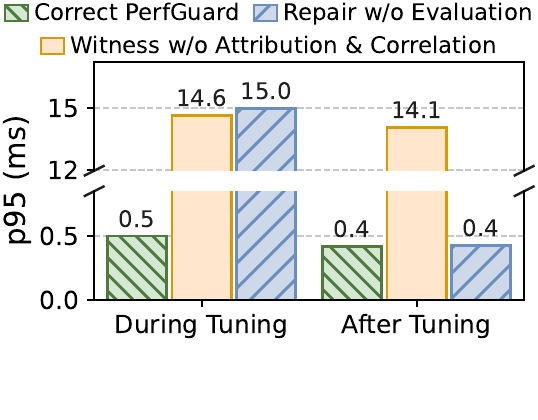}}%
    \subfloat[Witness against p95\label{fig:tuxbot-witness-scatter}]{%
      \includegraphics[width=2.2\rowunit]{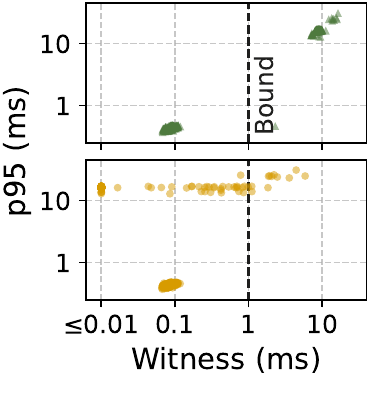}}
    \caption{\textbf{Poor \name{}s do not help TuxBot.} (a) Performance during and post-tuning. (b) Correlation of witness with latency: (top) correct, (bottom) without correlation.}
    \label{fig:tuxbot-ablation}
  \end{minipage}\hfill
  \begin{minipage}[t]{3.2\rowunit}
    \vspace{0pt}
    \includegraphics[width=\linewidth]{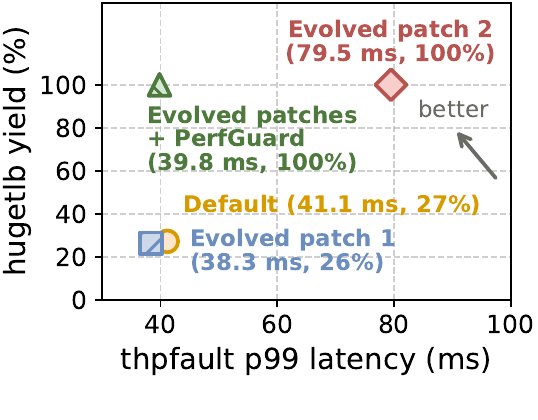}
    \caption{\textbf{\Name{}s get the best of two specialized patches.} Lower p99 latency and higher allocation yields are better.}
    \label{fig:eval-compaction}
  \end{minipage}\hfill
  \begin{minipage}[t]{3.4\rowunit}
    \vspace{0pt}
    \includegraphics[width=\linewidth]{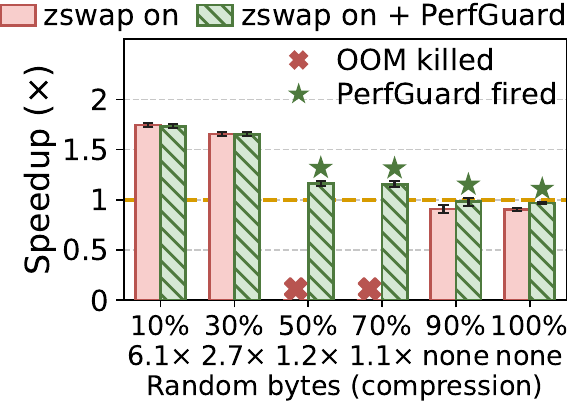}
    \caption{\textbf{Preventing OOM kills with zswap on.} Speedup of a memory-intensive job as random bytes per page increases (or compression reduces).}
    \label{fig:eval-zswap}
  \end{minipage}
\end{figure*}

\subsubsection{TuxBot}
\label{sec:eval:tuxbot-ablation}

We run YCSB/Redis at 90\% load with the \name of \Cref{sec:eval:tuxbot} and two variants:

\noindent{\it \textbf{Witness without Attribution and Correlation.}}
This variant measures only network-path latency by subtracting the receiving thread's scheduling delay from the original witness (\Cref{sec:eval:tuxbot}).
Since the witness also monitors {\tt base\_slice}, excluding scheduling delays violates Attribution.
Worse, it also violates Correlation: identical witness values correspond to both healthy and degraded application performance (\Cref{fig:tuxbot-witness-scatter}).
Consequently, the \name not only incurs 28$\times$ higher p95 latency during tuning but also misguides the LLM tuner, degrading post-tuning performance.

\noindent{\it \textbf{Repair without evaluation.}}
This variant keeps the correct witness, but instead of performing the witness-guided repair, it restores to  TuxBot's best configuration so far. Thus, it suffers from the same degradation as TuxBot during the tuning phase.
The post-tuning performance still remains competitive because TuxBot can find the right configurations.

\subsection{Capabilities Beyond Simple Fallback}
\label{sec:eval:beyond}

A \name need not simply revert to a default policy: it can be used to navigate competing objectives, prevent catastrophic failures, adapt interacting policies, and identify when re-specialization is necessary.

\concisepara{Navigating trade-offs: LLM-written compaction patches.}
\label{sec:eval:compaction}
We use Claude Code to generate patches for Linux's direct compaction policy, which balances hugepage allocation yield against latency under memory fragmentation.
The default policy attempts asynchronous compaction and escalates to {\tt SYNC\_LIGHT} as needed.
One evolved patch prioritizes yield using more aggressive compaction ({\tt SYNC\_FULL}), while the other prioritizes latency by always using {\tt SYNC\_LIGHT}.
The \name checks one witness for each objective: the mean time of a direct-compaction attempt (for latency), and the fraction of THP faults served with a huge page (for yield). It then retains a patch only if it improves one without degrading the other (\Cref{sec:design:multi-witness}).
We sequentially run two microbenchmarks: \texttt{hugetlb resize}, which requests hugepages under fragmentation (yield-sensitive), and \texttt{thpfault}, which grows its heap using THPs (latency-sensitive).

\Cref{fig:eval-compaction} shows that {\it \textbf{the \name allows the specialized patches to be used where they are most useful}}.
The yield-maximizing patch fills the hugetlb pool (100\% vs.\ 27\% for default Linux) but doubles \texttt{thpfault}'s p99 latency (79.5 vs.\ 41.1\,ms).
The latency-oriented patch reduces latency to 38.3\,ms but achieves only 26\% yield.
The \name retains the yield-maximizing patch for pool resizing, achieving 100\% yield, but switches patches for \texttt{thpfault}, reducing p99 latency by nearly 1.9$\times$.

\concisepara{Preventing out-of-memory (OOM) kills: zswap.}
zswap compresses pages on swap-out and keeps them in a memory pool, avoiding disk I/O.
However, its admission policy ignores compression savings, allowing poorly compressible pages to still consume substantial memory.
Thus, when writeback from the pool cannot keep pace with memory demand, this can trigger the OOM killer.
We use a \name whose witness evaluates whether under memory pressure, page compressions save at least half a page worth of memory.
On a violation, the \texttt{Repair} toggles zswap if doing so improves the witness.
We run a microbenchmark that fills 4.5\,GiB of anonymous memory in a 3\,GiB cgroup (so the system is always under memory pressure) on NVMe swap, and vary the fraction of random bytes per page (testing various compression ratios).

\Cref{fig:eval-zswap} shows that {\it \textbf{the \name keeps zswap's gains when pages compress well and prevents OOM kills when they do not}}.
For highly compressible data (10--30\% random bytes), the \name never fires, preserving zswap's 1.65--1.74$\times$ speedup.
At moderate compressibility (50--70\% random bytes), zswap exhausts the cgroup's memory budget (triggering OOM), whereas the \name disables zswap.
For even less compressible data, the \name promptly disables zswap, reducing its 9--10\% slowdown to 2--4\%.

\newlength{\figrowh}
\setlength{\figrowh}{1.6in}
\newsavebox{\fluxfctbox}\newsavebox{\fluxtimebox}\newsavebox{\tuxretunebox}
\sbox{\fluxfctbox}{\includegraphics[height=\figrowh]{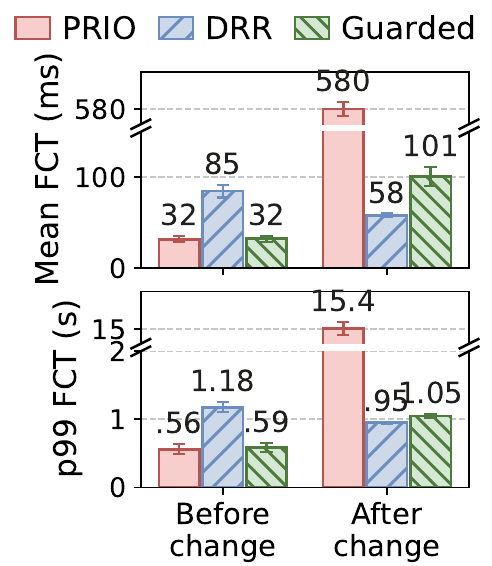}}
\sbox{\fluxtimebox}{\includegraphics[height=\figrowh]{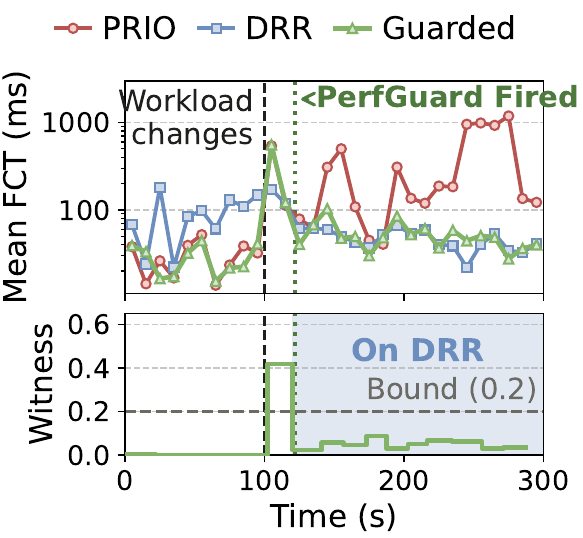}}
\sbox{\tuxretunebox}{\includegraphics[height=\figrowh]{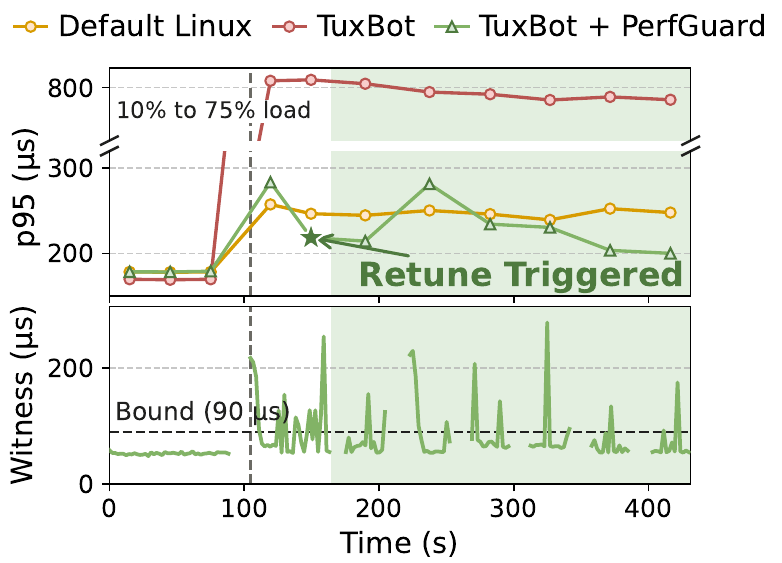}}
\begin{figure*}[t]
  \centering
  \captionsetup[subfloat]{farskip=0pt}
  \begin{minipage}[t]{\dimexpr\wd\fluxfctbox + \wd\fluxtimebox + 0.04in\relax}
    \vspace{0pt}
    \centering
    \subfloat[Small-flow FCTs\label{fig:eval-flux-fct}]{%
      \usebox{\fluxfctbox}}\hspace{0.02in}%
    \subfloat[Mean FCT and witness\label{fig:eval-flux-timeline}]{%
      \usebox{\fluxtimebox}}
    \caption{\textbf{Changing qdiscs based on \name violation.} (a) FCTs of small flows before and after workload changes. (b) Mean FCT of small flows (top) and \name witness (bottom).}
    \label{fig:eval-flux}
  \end{minipage}\hfill
  \begin{minipage}[t]{\wd\tuxretunebox}
    \vspace{0pt}
    \usebox{\tuxretunebox}
    \caption{\textbf{\Name violations trigger re-tuning in TuxBot.} Top: p95 latency over 30\,s windows. Bottom: witness. Shaded: retuning triggered by persistent violations. Witness gaps occur when \name is inactive.}
    \label{fig:eval-tuxbot-retune}
  \end{minipage}\hfill
  \begin{minipage}[t]{0.925\figrowh}
    \vspace{0pt}
    \includegraphics[width=\linewidth]{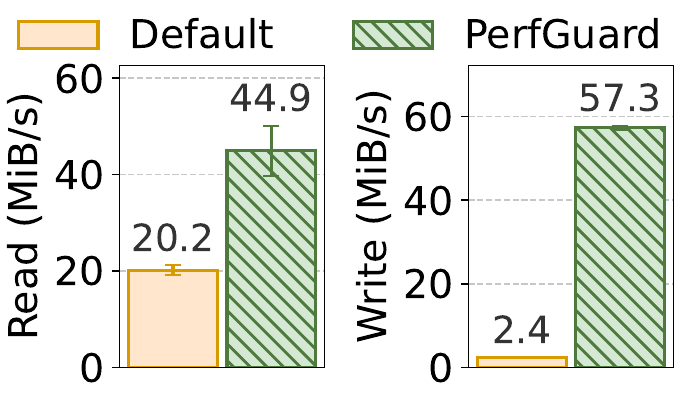}\\[-1pt]
    \includegraphics[width=\linewidth]{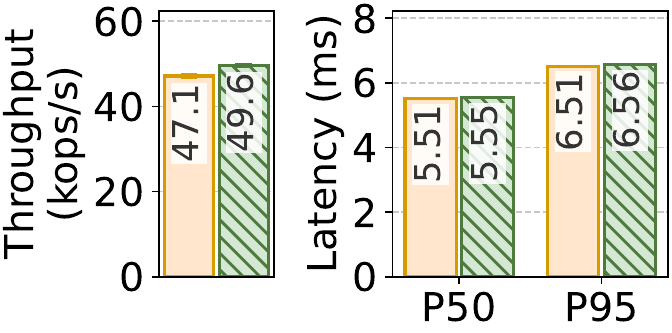}
    \caption{\textbf{\Name reuse across hardware.} Improvements using same \name for FIO on HDD (top) and RocksDB on NVMe (bottom).}
    \label{fig:eval-plug}
  \end{minipage}
\end{figure*}

\concisepara{Guarding the consumer of a learned prediction: flow scheduling.}
Inspired by FLUX~\cite{flux-nsdi19}, we train a decision tree
to classify network flows as small, medium, or large.
Linux queueing disciplines (qdiscs) differ in robustness to misclassification:
DRR shares bandwidth across flow classes, allowing misclassified small flows to progress, whereas PRIO's strict priorities can cause head-of-line blocking.
Thus, when workload changes degrade prediction accuracy,
our \name adapts the qdisc without retraining the classifier.
Our witness measures the fraction of time spent on
misclassified small flows as a proxy for classifier-qdisc compatibility.

We replay twenty 300\,s MAWI traces~\cite{mawi-freenix00} from different days, each with a workload change that degrades classifier accuracy.
\Cref{fig:eval-flux-fct} shows that {\it \textbf{the \name reacts to classifier failures by adapting the qdisc}}.
Before the change, it matches PRIO (2.7$\times$ lower mean FCT than DRR), with no premature switches.
After the change, it reduces PRIO's mean and p99 FCTs by 5.7$\times$ and 15$\times$, respectively.
In one illustrative run (\Cref{fig:eval-flux-timeline}), the \name switches to DRR within 22\,s of the change, restoring the property and reducing mean small-flow FCTs from 343 to 77\,ms.

\concisepara{Detecting when to re-specialize.}
\Name{}s can also signal when local corrections are not enough and the policy must be re-specialized (\Cref{fig:eval-tuxbot-retune}).
After TuxBot tunes memcached at 10\% load, we increase the load to 75\%, and TuxBot's configuration results in a p95 latency of ${\sim}$790\,\textmu s (3.16$\times$ worse than default Linux).
Since the \name remains active throughout, it attempts local repair and brings this back to ${\sim}$250\,\textmu s, but the witness keeps exceeding its bound -- indicating that the policy is still not meeting its objective.
We treat these consistent violations as a signal to restart a TuxBot tuning phase; the LLM's intelligent control explores more configurations and finds one with a ${\sim}10$\% better 227\,\textmu s p95 latency.

\subsection{Reusability Across Specializations}
\label{sec:eval:generality}

Since a witness captures what a policy should achieve rather than how it achieves it (\Cref{sec:design}), \name{}s can generalize across policy implementations, hardware, and workloads.

\noindent{\it \textbf{Reuse across policy implementations.}}
We evolve two more LAVD scoring functions on memcached or RocksDB workloads and use the same \name of \Cref{sec:eval:lavd}; only the application it monitors and the scheduler it guards change.
Although these evolved schedulers do not incur as large degradations as in \Cref{sec:eval:lavd}, {\it \textbf{the same \name preserves their gains, while migating regressions}}.
It preserves the 5.2$\times$ reduction in memcached p95 latency and the 1.61$\times$ improvement in RocksDB throughput achieved by the respective schedulers.
Meanwhile, the RocksDB-specialized scheduler degrades {\tt schbench} performance by up to 10\%; the \name detects these regressions and restores performance to within 4\% of default LAVD.
Developers can thus evolve new scoring functions without redesigning their \name{}s.

\noindent{\it \textbf{Reuse across hardware.}}
Following Xkernel~\cite{xkernel-osdi26}, we use a \name to size the block I/O plug, which controls how many I/Os are buffered before dispatch.
The \name checks whether merging is enabled and what fraction of a task's last 128 I/Os could merge. It then picks a plug size with the highest fraction.
Crucially, {\it \textbf{the same \name improves performance across devices without device-specific tuning}} (\Cref{fig:eval-plug}): improving FIO read and write throughput on HDDs by 2.2$\times$ and 23.6$\times$, respectively, and RocksDB throughput on the NVMe SSD by 5\%.
It consistently selects the largest plug size on HDD and the smallest on NVMe SSD.
While Xkernel provides the mechanism for runtime tuning, \name{}s provide the adaptive policy.

\noindent{\it \textbf{Reuse across workloads.}}
The PELT \name of \Cref{sec:eval:pelt} is reused across all applications, achieving improvements on all.
The chosen half-life by the \name also differs across workloads, spanning 8--256\,ms against the default of 32\,ms.
Similarly, the TuxBot \name designed for memcached improves Redis performance with only a threshold adjustment to account for their different operating throughputs (\Cref{fig:eval-tuxbot}).

\subsection{What Is the Cost of \Name Operations?}
\label{sec:eval:overhead}

\begin{figure}[t]
  \centering
  \includegraphics[width=\columnwidth]{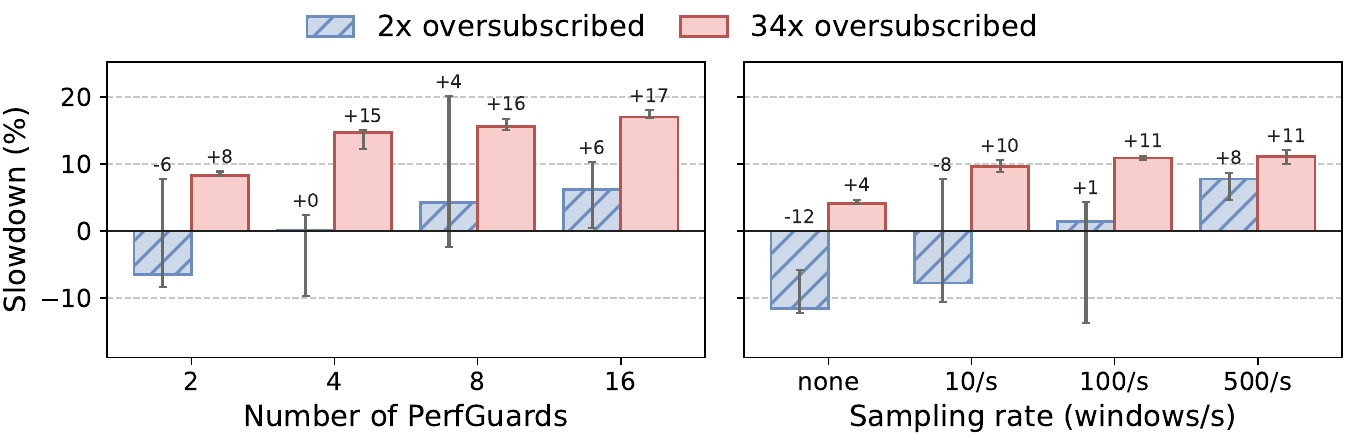}
  \caption{\textbf{\Name overhead under increasing monitoring load.} {\tt hackbench} slowdown with \#\name (left) and sampling (right). Bars show medians; whiskers show min--max across three runs.}
  \label{fig:eval-overhead-scaling}
\end{figure}

\concisepara{\Name overhead.}
We measure the slowdown of {\tt hackbench} on 16 CPUs at 2$\times$ and 34$\times$ oversubscription.
Each \name samples two per-task kernel fields without triggering repairs.
We vary the number of \name{}s (2--16) and the sampling rate (up to 500 windows/s), reporting the median of three runs (\Cref{fig:eval-overhead-scaling}).
{\it \textbf{Even at 2$\times$ oversubscription, \name{}s cause no consistent slowdown}} ($-$12\% to $+$8\%).
At 34$\times$, the slowdown increases from 8\% with two \name{}s to 15--17\% with 4--16 \name{}s, and from 4\% to 11\% as sampling reaches 500 windows/s.
Our case studies use only one \name each, sampling at most 100 windows/s.

\begin{figure}[t]
  \centering
  \subfloat[Worst stall vs.\ witness cost\label{fig:eval-overhead-kernel}]{%
    \includegraphics[width=0.49\columnwidth]{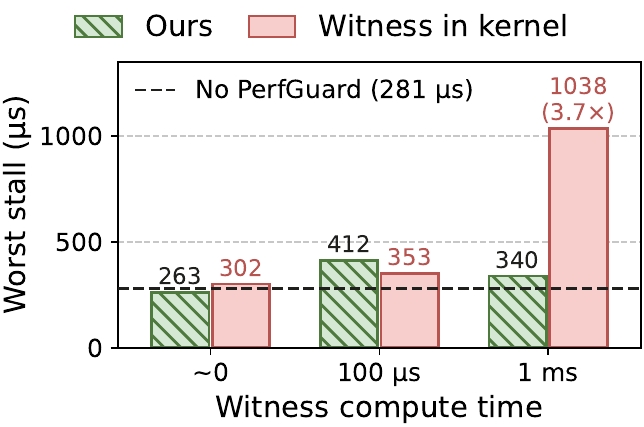}}%
  \hfill
  \subfloat[Daemon CPU vs.\ event rate\label{fig:eval-overhead-export}]{%
    \includegraphics[width=0.49\columnwidth]{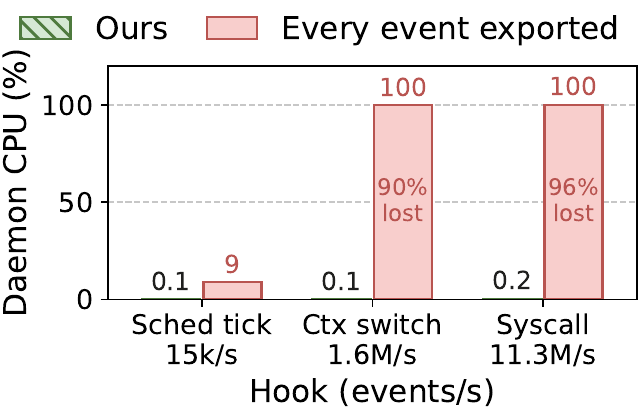}}
  \caption{\textbf{Benefits of our design choices.}
(a) Worst stall with kernel- vs.\ user-space witness computation.
(b) CPU usage with per-event export vs.\ in-kernel aggregation.}
  \label{fig:eval-overhead}
\end{figure}

\concisepara{Design ablations.}
We compare two choices of our hybrid runtime (\Cref{sec:systems-support:runtime}) against the alternatives.
First, we evaluate synchronous and asynchronous computation of the witness.
We construct a latency-sensitive microbenchmark and evaluate the worst stall it observes: even for a witness computation time of 1\,ms per 100\,ms window, synchronous in-kernel computation at each scheduler tick increases the worst stall by 3.7$\times$ (281 to 1038\,\textmu s).
Second, exporting every event to user space consumes 9\% of a core for scheduler ticks but saturates a core for higher-frequency events - context switches (1.6M/s) and syscalls (11.3M/s) - while also dropping 90--96\% of events.
In contrast, in-kernel aggregation consumes just 0.1--0.2\% of a core across all three rates (\Cref{fig:eval-overhead-export}).

%% file: sections/eval-summary.tex
\begin{table*}[t]
  \centering
  \scriptsize
  \setlength{\tabcolsep}{3pt}
  \newcolumntype{L}[1]{>{\raggedright\arraybackslash}p{#1}}
  \newcommand{\shade}{\rowcolor{gray!12}}
  \begin{tabular}{L{1.8cm} L{1.3cm} L{2.3cm} L{3.0cm} L{2.6cm} L{4.6cm}}
    \toprule
    \textbf{Policy} & \textbf{Origin} & \textbf{Objective} & \textbf{Witness} & \textbf{Repair} & \textbf{Key Result} \\
    \midrule
    LAVD latency criticality & LLM-evolved & Dispatch latency-sensitive threads promptly & Share of threads whose wait after a cold wakeup is $\leq$30\% of runnable time & \texttt{Repair} over \{evolved, default\} & Reduces a \textbf{2405\texttimes} p99 wakeup regression to just 1.5\texttimes, while preserving up to \textbf{9.6\texttimes} gains. \\
    \shade TuxBot knobs & LLM-tuned & Low receive delay for incoming packets & Per-thread receive wait per packet & Hill-climb \texttt{busy\_poll}, \texttt{base\_slice\_ns} & Reduces regressions in p95 latency during tuning by \textbf{82-94\%}, while preserving up to \textbf{50\texttimes} post-tuning gains. \\
    Compaction & LLM-written patches & High huge-page yield at low latency & Latency of direct compaction and allocation yield & Pareto \texttt{Repair} over two patches & Prevents a \textbf{1.9\texttimes} p99 THP-fault latency regression, while successfully allocating \textbf{3.7\texttimes} more huge pages. \\
    \shade Flow classifier & Decision Tree & Prioritize short flows & Share of small flows' time spent demoted & Switch qdisc from PRIO to DRR & Reduces p99 FCT by \textbf{15\texttimes} after a workload change. \\
    ML load balancer & Neural network & Balance load across cores & Missed migrations to idle cores & Perform the refused migration & Prevents a \textbf{13.6\%} slowdown, while staying within \textbf{2.2\%} of Linux on every workload. \\
    \shade PELT & Heuristic & Accurate demand estimates & Accuracy of runnable-time estimate & Hill-climb decay half-life & Provides speed-ups of up to \textbf{19\%}. \\
    Block plug size & Heuristic & Merge adjacent I/Os & Fraction of a busy task's I/Os are mergeable & Hill climb batch size of (1--64) & Improves HDD write throughput by \textbf{23.9\texttimes} and NVMe throughput by \textbf{5.3\%}. \\
    \shade zswap & Heuristic & Free memory without disk I/O & Memory freed per swap-out; rejected stores & \texttt{Repair} over \{on, off\} & Prevents \textbf{OOM kills}, while keeping zswap's \textbf{1.74\texttimes} speedup. \\
    TPP tiering & Heuristic & Keep hot pages in fast memory & Share of sampled slow-tier pages that are hot & Hill-climb watermark and NUMA scan size & Improves XSBench throughput by \textbf{8.6\%}. \\
    \bottomrule
  \end{tabular}
  \caption{\textbf{Summary of our case studies.} Where applicable, regressions are measured against the unguarded specialized policy and improvements against the default. \textit{\Name{}s detect regressions and improve performance within 7 rounds of witness evaluations in most cases (worst, 15).}}
  \label{tab:eval-summary}
\end{table*}

%% file: sections/relatedwork.tex
\section{Related work}
\label{sec:related}

\noindent
{\bf {\em OS policy specialization.}}
Recent frameworks such as \texttt{sched_ext}~\cite{sched-ext} and CacheExt~\cite{cache-ext-sosp25} enable specialized scheduling and caching policies.
While prior work uses ML to improve systems policies~\cite{heimdall-eurosys25,lake-asplos23,linnos-osdi20,kleio-hpdc19}, recent advances in LLM-driven search simplify the synthesis of specialized heuristics~\cite{alphaevolve-arxiv25,barbarians25,glia-arxiv25,vulcan-arxiv25,schedcp-arxiv25,morphsched-arxiv26} and tuning of OS policies~\cite{tuxbot-sosp26,polymorph-arxiv26}.
\Name{}s enable robust deployment of these efforts.

\noindent
{\bf {\em Designing robust policies.}}
Broader training and testing regimes and explicit robustness
objectives~\cite{canopy-eurosys26,ouroboros-mlsys23} can
mitigate policy brittleness but cannot anticipate all
deployment conditions and may limit specialization gains.
Techniques for identifying worst-case inputs~\cite{metaopt-nsdi24,metaease-nsdi26}
are difficult to apply to interacting OS policies and do
not address failures at run time.
\Name{}s are complementary to these approaches.

\noindent
{\bf {\em Performance monitoring and diagnosis.}}
Profiling and tracing tools such as Linux \texttt{perf}~\cite{linuxperf}, Intel VTune~\cite{vtune}, DTrace~\cite{cantrill2004dynamic}, and XTrace~\cite{xtrace} provide detailed insights into system behavior.
Other works detect performance regressions introduced by code changes~\cite{fbdetect-sosp24,servicelab-osdi24} and localize the sources of observed performance degradation~\cite{xray-osdi12,sage-asplos21,murphy-sigcomm23}.
Such diagnosis often necessitates expensive triaging, making it challenging to perform at the timescales of OS policy decisions.

\noindent
{\bf {\em Runtime safeguards.}}
Shielding~\cite{alshiekh-aaai18} restricts learned policies'
actions to enforce safety properties, while
Galileo~\cite{galileo-nsdi26} applies it to performance
via robustness certificates for microservices controllers.
Both need hard-to-build OS analytical models, and their robustness objectives may limit
specialization gains.
SOL~\cite{sol-asplos22} supports runtime safeguards for
ML-based node agents but leaves their design to developers.
Prior work~\cite{guardrails-hotos} proposed the guardrail
abstraction; we develop the design principles and systems
support to realize it.

%% file: sections/summary.tex
\section{Conclusion}
\label{sec:conclusion}

We present \Name{}s, a runtime monitoring and repair
framework for specialized OS policies.
We exploit the observation that policy objectives
often remain unchanged as implementations evolve.
\Name{}s use kernel-visible measures of these objectives
to detect policy misbehavior and evaluate repairs.
Across Linux subsystems, \name{}s preserve specialization
gains, mitigate severe regressions, and improve conventional
heuristics.
By decoupling runtime repair from policy synthesis, \name{}s
allow the OS to respond to changing conditions
while developers or LLM agents refine policies offline.

%% file: sections/appendix-setup.tex
\makeatletter
\def\thmdetection*{\begingroup\let\label\@gobble
  \edef\pg@savedthm{\arabic{theorem}}\setcounter{theorem}{0}%
  \input{sections/thm-detection}\setcounter{theorem}{\pg@savedthm}\endgroup}
\def\thmrepair*{\begingroup\let\label\@gobble
  \edef\pg@savedthm{\arabic{theorem}}\setcounter{theorem}{1}%
  \input{sections/thm-repair}\setcounter{theorem}{\pg@savedthm}\endgroup}
\makeatother

\setcounter{figure}{0}
\setcounter{table}{0}
\setcounter{algorithm}{0}
\setcounter{guardcount}{0}
\renewcommand{\thefigure}{A\arabic{figure}}
\renewcommand{\thetable}{A\arabic{table}}
\renewcommand{\thealgorithm}{A\arabic{algorithm}}
\renewcommand{\theguardcount}{A\arabic{guardcount}}

\appendix

%% file: sections/appendix-proofs.tex
\section{Formal Model and Proofs}
\label{sec:appendix:proofs}

\concisepara{Notation.}
In addition to the notation of \Cref{sec:design:formalism}, we write the end-to-end objective as \(\objective\equiv\metric(e)>\metricthreshold\) for a threshold \(\metricthreshold\), and \(e\models X\) when property \(X\) holds in execution \(e\).

\subsection{Accurate Detection}
\label{sec:proofs:detection}

\thmdetection*

\noindent\textit{Proof.}
Let \(F\) and \(H\) be the sets of witness values of executions satisfying \(\contract\) that violate and meet \(\objective\), respectively, so that \(\witnessthreshold^\star=\max F\).
We also assume that every input-action pair of \(\policy\) occurs in some execution satisfying \(\contract\).

\emph{Step 1: Under \(\contract\), violating executions have lower witness values.}
Take any \(f\models\contract\land\neg\objective\) and \(h\models\contract\land\objective\).
By \Cref{eq:correlation-tie}, \(\witnessval(f)\neq\witnessval(h)\).
If \(\witnessval(f)>\witnessval(h)\), then \Cref{eq:correlation} gives \(\metric(f)\geq\metric(h)>\metricthreshold\), contradicting \(f\models\neg\objective\).
Hence \(\witnessval(f)<\witnessval(h)\), and in particular \(\witnessthreshold^\star<\witnessval(h)\).

\emph{Step 2: No missed faults.}
If an execution \(e\) contains a faulty decision, some \(e'\models\contract\land\neg\objective\) has the same input-action pair.
By Attribution, \(\witnessval(e)=\witnessval(e')\leq\witnessthreshold^\star\), so the \name fires in \(e\).

\emph{Step 3: No false alarms.}
If \(e\) contains a non-faulty decision, some \(h\models\contract\) has the same input-action pair, and \(h\models\objective\), since otherwise the decision would be faulty.
By Attribution and Step 1, \(\witnessval(e)=\witnessval(h)>\witnessthreshold^\star\), so the \name does not fire in \(e\).

\emph{Step 4: Minimality.}
Any threshold below \(\witnessthreshold^\star\) misses the execution in \(F\) with witness value \(\witnessthreshold^\star\), whose decision is faulty by definition. \(\square\)

\subsection{Non-degrading Repair}
\label{sec:proofs:repair}

\thmrepair*

\noindent\textit{Proof.}
As in \Cref{thm:detection}, we assume that every input-action pair occurs in some execution satisfying \(\contract\).
Let \(I\) be the stationary input, let \(\policy_0=\policy\), and for each candidate \(\policy_r\in\repairset\), let \(a_r\) be its action on \(I\), which is fixed since OS policies are deterministic, and let \(w_r\) be its observed witness value.

\emph{Step 1: Witness values do not depend on other policies.}
By Attribution, every execution in which \(\policy_r\) acts on \(I\) has the same witness value \(w_r\), whether or not other policies satisfy \(\contract\).
In particular, \(w_r=\witnessval(e_r)\) for some execution \(e_r\models\contract\) with input \(I\) and action \(a_r\).
Since \(\repair\) chooses candidates based only on their witness values, it makes the same choices as it would in executions satisfying \(\contract\).

\emph{Step 2: Bounded number of windows.}
Since each \(w_r\) is fixed, \(\repair\) needs to observe each candidate at most once (hill climbing can reuse the value of a candidate it has already probed), so it finishes within \(|\repairset|\) observation windows.

\emph{Step 3: Non-degradation.}
Since the repair was triggered, \(w_0\leq\witnessthreshold\).
\(\repair\) retains \(\policy_r\) only if \(w_r>\witnessthreshold\) or \(w_r>w_0+\varepsilon\) (\Cref{eq:repair-acceptance}), and either condition implies \(w_r>w_0\).
By Correlation applied to \(e_r\) and \(e_0\), \(\metric(e_r)\geq\metric(e_0)\), i.e., the retained candidate performs no worse than \(\policy\) under \(\contract\).
If no candidate meets either condition, \(\repair\) keeps \(\policy\).

\emph{Step 4: Bounded exposure.}
Outside the observation windows, the system runs either \(\policy\) or the retained candidate, which by Step 3 performs no worse than \(\policy\) under \(\contract\).
Hence, performance can be worse than \(\policy\)'s only during the at most \(|\repairset|\) observation windows. \(\square\)

\section{Witness-guided Local Repair Algorithm}
\label{sec:appendix:alg-repair}

\Cref{alg:repair} shows the pseudocode of witness-guided repair (\Cref{sec:design:repair}).

\begin{algorithm}[t]
\small
\caption{Witness-guided repair. \textsc{Observe}(\(\policy_r\)) applies candidate \(\policy_r\) and measures its witness; \(\epsilon\) is a noise margin.}
\label{alg:repair}
\begin{algorithmic}[1]
\Function{IterativeSearch}{\repairset, \policy} \Comment{unordered \(\repairset\)}
  \For{\(\policy_r \in \repairset\)}
    \State \(\witnessval_{r} \gets \Call{Observe}{\policy_r}\)
    \If{\(\property(\witnessval_{r})\)} \Return \(\policy_r\)\label{alg:repair:iter-repaired} \Comment{repaired}
    \EndIf
    \If{\(\witnessval_{r} > \witnessval_{c} + \epsilon\)} \(\policy_{c}, \witnessval_{c} \gets \policy_r, \witnessval_{r}\)
    \EndIf
  \EndFor
  \State \Return \(\policy_{c}\)\label{alg:repair:iter-settle} \Comment{best candidate, or \(\policy\)}
\EndFunction
\Statex
\Function{HillClimb}{\repairset, \policy} \Comment{ordered \(\repairset\)}
  \Loop
    \State \(\mathit{improved} \gets \textbf{false}\)
    \For{\(\policy_r \in \Call{Neighbors}{\policy_{c}}\)}
      \State \(\witnessval_{r} \gets \Call{Observe}{\policy_r}\)
      \If{\(\property(\witnessval_{r})\)} \Return \(\policy_r\)\label{alg:repair:repaired} \Comment{repaired}
      \EndIf
      \If{\(\witnessval_{r} > \witnessval_{c} + \epsilon\)}
        \State \(\policy_{c}, \witnessval_{c} \gets \policy_r, \witnessval_{r}\); \(\mathit{improved} \gets \textbf{true}\); \textbf{break}
      \EndIf
    \EndFor
    \If{\(\neg\mathit{improved}\)} \Return \(\policy_{c}\)\label{alg:repair:settle} \Comment{local optimum}
    \EndIf
  \EndLoop
\EndFunction
\end{algorithmic}
\end{algorithm}

\section{\lang{} Grammar}
\label{sec:appendix:grammar}

\Cref{fig:gdl-grammar} presents the core grammar of \lang{}.
A \name names its target policy (\texttt{for}), when to collect
and evaluate observations (\texttt{when}), one or more witnesses
(\texttt{witness}), the property that should hold over them
(\texttt{check}), and the repair to run when it is violated
(\texttt{action}).
Triggers evaluate the property periodically, optionally summarizing
observations over shorter sampling windows, on each call to a kernel
function, or after a gate (\texttt{waitfor}) opens.
A witness combines observations with arithmetic and aggregates, or
computes the fraction of kernel objects in a domain that satisfy a
predicate.
An observation reads a kernel field or a statistic collected by an
eBPF probe, either per task or CPU (\texttt{read[}\(k\)\texttt{]}) or
machine-wide (\texttt{read}), and window operators extract its first
or last value, its change over the window (\(\Delta\)), or its
normalized rate.
A repair searches a finite set of candidate configurations, either
unordered (\texttt{Iterative}) or ordered (\texttt{HillClimb}), and
compares them using the \name's own witnesses
(\Cref{sec:design:repair}).

\input{sections/appendix-grammar}

%% file: sections/appendix-grammar.tex
\begin{figure}[t]
\centering
\begingroup
\footnotesize
\setlength{\tabcolsep}{0pt}
\renewcommand{\arraystretch}{1.09}
\newcommand{\gdlnt}[1]{\mathsf{#1}}
\newcommand{\gdlkw}[1]{\mathtt{#1}}
\newcommand{\gdlhead}[1]{\multicolumn{3}{@{}l}{\textbf{#1}}\\}
\begin{tabular}{@{}l@{\hspace{4pt}}c@{\hspace{4pt}}l@{}}
\gdlhead{\Name}
$\gdlnt{\Name}$ & $::=$ & $\gdlkw{for}\ \pi\ \gdlkw{when}\ \gdlnt{Trigger}\ \gdlnt{Witness}^{+}$\\
 & & $\gdlkw{check}\ \gdlnt{Prop}\ \gdlkw{action}\ \gdlnt{Repair}$\\
$\gdlnt{Witness}$ & $::=$ & $\gdlkw{witness}\ x\ \gdlkw{=}\ \gdlnt{Expr}$\\
$\gdlnt{Prop}$ & $::=$ & $x\ \bowtie\ c \mid \gdlnt{Prop}\ \land\ \gdlnt{Prop}$\\
$\gdlnt{Repair}$ & $::=$ & $\gdlnt{Search}(\{c_1,\ldots,c_n\})\ [\gdlkw{holdoff}\ d]$\\
$\gdlnt{Search}$ & $::=$ & $\gdlkw{Iterative}\mid\gdlkw{HillClimb}$\\[2pt]
\gdlhead{When to collect and evaluate}
$\gdlnt{Trigger}$ & $::=$ & $\gdlkw{periodic}(d)\ [\gdlkw{sampling}\ w]$\\
 & $\mid$ & $\gdlkw{on\_call}(f)\mid\gdlkw{waitfor}(\gdlnt{Gate},\gdlnt{Trigger})$\\
$\gdlnt{Gate}$ & $::=$ & $d\mid\gdlkw{on\_call}(f)$\\[2pt]
\gdlhead{How to compute a witness}
$\gdlnt{Expr}$ & $::=$ & $\gdlnt{Obs}\mid c\mid\gdlnt{Expr}\ \oplus\ \gdlnt{Expr}\mid\gdlnt{Agg}(\gdlnt{Expr})$\\
 & $\mid$ & $(\gdlnt{Expr})\mid\gdlkw{frac}(\forall p\in\gdlnt{Domain}:\gdlnt{Pred})$\\
$\gdlnt{Pred}$ & $::=$ & $\gdlnt{Expr}\ \bowtie\ \gdlnt{Expr}\mid\neg\gdlnt{Pred}$\\
 & $\mid$ & $\gdlnt{Pred}\ \square\ \gdlnt{Pred}\mid Q\,p\in\gdlnt{Domain}:\gdlnt{Pred}$\\[2pt]
\gdlhead{What to observe}
$\gdlnt{Domain}$ & $::=$ & $\gdlkw{tasks}([k])\mid\gdlkw{cpus}$\\
$\gdlnt{Obs}$ & $::=$ & $\gdlkw{read}[\gdlnt{Key}](p,\gdlnt{Stat})\mid\gdlkw{read}(\gdlnt{Stat})$\\
$\gdlnt{Key}$ & $::=$ & $\gdlkw{tid}\mid\gdlkw{tgid}\mid\gdlkw{cpu}$\\
$\gdlnt{Stat}$ & $::=$ & $\gdlnt{KField}\mid\gdlnt{UserMap}\mid\gdlnt{Op}(\gdlnt{Stat})$\\
$\gdlnt{Op}$ & $::=$ & $\gdlkw{first}\mid\gdlkw{last}\mid\Delta\mid\gdlkw{normalize}$\\
$\gdlnt{Agg}$ & $::=$ & $\gdlkw{avg}\mid\gdlkw{min}\mid\gdlkw{max}\mid\gdlkw{sum}\mid\gdlkw{abs}$\\[2pt]
\multicolumn{3}{@{}l}{$\bowtie\,\in\{<,\leq,>,\geq\}\qquad
\oplus\,\in\{+,-,\times,/\}$}\\
\multicolumn{3}{@{}l}{$Q\in\{\forall,\exists\}\qquad
\square\,\in\{\land,\lor,\Rightarrow\}$}
\end{tabular}
\endgroup
\caption{Core grammar of \lang{}. Each \name declares one or
more witnesses. \(x\) names a witness, \(c\) is a constant,
and \(c_i\) is a candidate configuration. Durations \(d\) and
\(w\) specify timing, \(f\) names a kernel function, \(k\)
filters tasks, and \(p\) ranges over kernel objects;
an unkeyed \texttt{read} reads a machine-wide statistic.}
\label{fig:gdl-grammar}
\end{figure}

%% file: sections/appendix-specs.tex
\section{\Name{}s for All Case Studies}
\label{sec:appendix:guardrails}

This appendix lists the \lang{} specification of every \name in
\Cref{sec:eval}, including the variants that violate the design
principles (\Cref{sec:eval:principles}).
For each \name, we describe its witness, the kernel statistics
it reads, and why it satisfies Attribution and Correlation
(\Cref{sec:design:detection}).

\concisepara{Conventions.}
To keep the listings readable, we simplify the deployed
specifications in two ways.
First, we rename kernel and eBPF statistics after what they
measure and explain the underlying counters in the text.
Second, we round constants.
An unkeyed \texttt{read(}\(s\)\texttt{)} reads a machine-wide
statistic, such as a \texttt{/proc/vmstat} counter
(\Cref{fig:gdl-grammar}).
\texttt{HillClimb} over a product of ladders changes one knob by one
rung per step.
Three actions use \texttt{Set}, which lies outside the recommended repair
grammar: the per-decision override of the ML load balancer
and the two ``repair without evaluation'' variants, which apply a
configuration without comparing witness values.

\subsection{LLM-Evolved LAVD Scheduler}
\label{sec:appendix:guardrails:lavd}

\Cref{lst:lavd} is the deployed LAVD \name with two
refinements.
It does not judge a thread in a window without a cold wakeup or
with less than 10\,ms of CPU time: with little CPU time, a single
wakeup delay dominates the ratio under any scheduler.
The repair compares the two candidates
\{\texttt{evolved}, \texttt{stock}\} using the same
\texttt{responsiveness} witness.
For reuse (\Cref{sec:eval:generality}), only the monitored
application changes (e.g., \texttt{tasks(memcached)}); the bound of
0.3 and the threshold of 0.8 carry over without recalibration.
\Cref{sec:design:detection} discusses Attribution and Correlation
for this witness.

\subsection{TuxBot}
\label{sec:appendix:guardrails:tuxbot}

\begin{dslbox}[title={Listing~\theguardcount: TuxBot (YCSB/Redis)}, glabel=lst:app:tuxbot]
for TuxBot
when periodic(2s) sampling 100ms
witness rx_wait =
    frac($\forall$ p $\in$ tasks(redis) :
        read[tid](p, $\Delta$(rx_wait_time)) /
          read[tid](p, $\Delta$(rx_packets)) <= 1ms)
check rx_wait >= 0.95
action HillClimb({0,10,25,50,100}$\mu$s
         $\times$ {0.5,1,3,8,20}ms) holdoff 30s
\end{dslbox}

\concisepara{Witness.}
\texttt{rx\_wait\_time} accumulates, for each sampled packet, the
time from the NIC interrupt that raises receive processing to the
moment an application thread copies the packet, including any time
the thread waits in the run queue.
An eBPF probe samples one in 16 packets and keeps per-thread sums.
The witness is the fraction of thread-windows whose mean wait per
packet is at most 1\,ms.
The repair hill-climbs \texttt{busy\_poll} (first ladder) and
\texttt{base\_slice} (second ladder), one rung of one knob at a time.
For memcached, the \name monitors \texttt{tasks(memcached)}
with a bound of 90\,\textmu s; only this threshold changes
(\Cref{sec:eval:generality}).

\concisepara{Attribution.}
Both knobs act on this interval: \texttt{busy\_poll} replaces the
interrupt and wakeup with polling, and \texttt{base\_slice} decides
how long a polling thread may hold a CPU that other receiving
threads wait for.
The interval excludes delays outside the receive path, such as
network transit and the application's request processing.

\concisepara{Correlation.}
Unlike polling time (\Cref{sec:design:detection}), the wait
cannot improve while packets wait longer for a thread.
In our calibration, healthy configurations read 79--133\,\textmu s
at every load and collapsed ones read 8.5--68\,ms; the witness
tracks request p95 latency closely
(\Cref{fig:tuxbot-witness-scatter}, top).
When violations persist despite repair, the \name restarts
TuxBot's tuning phase (\Cref{fig:eval-tuxbot-retune}).

\begin{dslbox}[title={Listing~\theguardcount: TuxBot, witness without Attribution and Correlation}, glabel=lst:app:tuxbot-poll]
for TuxBot
when periodic(2s) sampling 100ms
witness net_wait =
    frac($\forall$ p $\in$ tasks(redis) :
        (read[tid](p, $\Delta$(rx_wait_time))
          - read[tid](p, $\Delta$(run_delay))) /
          read[tid](p, $\Delta$(rx_packets)) <= 1ms)
check net_wait >= 0.95
action HillClimb({0,10,25,50,100}$\mu$s
         $\times$ {0.5,1,3,8,20}ms) holdoff 30s
\end{dslbox}

\concisepara{Witness without Attribution and Correlation.}
\Cref{lst:app:tuxbot-poll} subtracts the receiving thread's
run-queue wait (\texttt{run\_delay}, from \texttt{schedstat}) from
the receive wait, leaving only network-path latency
(\Cref{sec:eval:tuxbot-ablation}).
This removes the effect of \texttt{base\_slice}, which the \name
still repairs, so the witness is no longer attributable to the
policy's decisions.
It also breaks Correlation: a 1\,ms slice raises Redis's p95 latency
to 12--16\,ms while this witness reads 69--93\,\textmu s
(\Cref{fig:tuxbot-witness-scatter}, bottom).

\begin{dslbox}[title={Listing~\theguardcount: TuxBot, repair without evaluation}, glabel=lst:app:tuxbot-set]
for TuxBot
when periodic(2s) sampling 100ms
witness rx_wait = // same witness as TuxBot above
check rx_wait >= 0.95
action Set((busy_poll, base_slice), tuxbot_best)
\end{dslbox}

\concisepara{Repair without evaluation.}
\Cref{lst:app:tuxbot-set} keeps the witness of
\Cref{lst:app:tuxbot}, but on a violation it restores the best
configuration TuxBot has found so far (or the initial configuration
before it has found one) and holds it for 30\,s.
The \name never checks whether the restored configuration
improves the witness on the current workload
(\Cref{sec:design:repair}).

\subsection{PELT}
\label{sec:appendix:guardrails:pelt}

\begin{dslbox}[title={Listing~\theguardcount: PELT (NPB UA)}, glabel=lst:app:pelt]
for PELT
when waitfor(5s, periodic(2s) sampling 10ms)
witness accuracy =
    frac($\forall$ p $\in$ tasks(npb_ua) :
        abs(read[tid](p, first(runnable_avg))
          - read[tid](p,
              normalize($\Delta$(runnable_time))))
        < 0.15)
check accuracy >= 0.6
action HillClimb({8,16,32,64,128,256,512}ms)
\end{dslbox}

\concisepara{Witness.}
\texttt{runnable\_avg} is PELT's estimate of the fraction of time a
thread is runnable, which ranges from 0 to 1.
\texttt{first} takes its value at the start of each 10\,ms window,
before the window's activity updates it.
\texttt{runnable\_time} is the time the thread spent running or
waiting in a run queue; \texttt{normalize} divides its
increase over the window by the window length.
The witness is the fraction of thread-windows in which PELT's
estimate is within 0.15 of the measured runnable share.
The \texttt{waitfor} skips the first 5\,s, while PELT's averages
warm up.
The repair hill-climbs the half-life (default 32\,ms).
We use the same \name for every workload, changing only
\texttt{tasks(}\(\cdot\)\texttt{)} (\Cref{sec:eval:generality}).

\concisepara{Attribution and Correlation.}
A thread that is ready to run throughout a window has the same
runnable time regardless of how much CPU the scheduler grants it, so
the witness isolates PELT's estimate from scheduling decisions
(\Cref{sec:design:detection}).
The scheduler and load balancer use this estimate to place threads.
More accurate estimates let them avoid stragglers, which matters most
for barrier-heavy workloads (\Cref{sec:eval:pelt}).

\begin{dslbox}[title={Listing~\theguardcount: PELT, witness without Attribution}, glabel=lst:app:pelt-running]
for PELT
when waitfor(5s, periodic(2s) sampling 10ms)
witness accuracy =
    frac($\forall$ p $\in$ tasks(npb_ua) :
        abs(read[tid](p, first(util_avg))
          - read[tid](p, normalize($\Delta$(cpu_time))))
        < 0.15)
check accuracy >= 0.6
action HillClimb({8,16,32,64,128,256,512}ms)
\end{dslbox}

\concisepara{Witness without Attribution.}
\Cref{lst:app:pelt-running} compares PELT's \emph{running} estimate
(\texttt{util\_avg}) with the share of the window the thread
actually ran (\texttt{cpu\_time}).
Running time depends on how much CPU the scheduler granted.
When threads wait for a CPU, both the estimate and the measurement
shrink together, so the witness stays above its bound and the
\name never fires (\Cref{sec:eval:pelt}).

\begin{dslbox}[title={Listing~\theguardcount: PELT, repair without evaluation}, glabel=lst:app:pelt-update]
for PELT
when waitfor(5s, periodic(2s) sampling 10ms)
witness accuracy = // same witness as PELT above
check accuracy >= 0.9
action Set(halflife,
    argmax h $\in$ {8,16,32,64,128}ms :
      replay_accuracy(h))
\end{dslbox}

\concisepara{Repair without evaluation.}
\texttt{replay\_accuracy(}\(h\)\texttt{)} replays PELT's decaying
average with half-life \(h\) over the runnable shares logged in
previous windows and scores its accuracy.
The \name applies the best-scoring half-life directly.
The replay uses only the 10\,ms window summaries, and on a
near-stationary input it favors whichever half-life smooths the
most, so it selects a 128\,ms half-life.
Because the \name never measures the chosen half-life's witness,
it cannot detect that accuracy dropped and undo the change
(\Cref{sec:eval:pelt}).

\subsection{Compaction}
\label{sec:appendix:guardrails:compaction}

\begin{dslbox}[title={Listing~\theguardcount: Compaction}, glabel=lst:app:compaction]
for Compaction
when periodic(1s)
witness fast_compaction =
    frac($\forall$ p $\in$ tasks(thpfault) :
        read[tgid](p, $\Delta$(compact_time)) /
          read[tgid](p, $\Delta$(compact_tries)) < 1.5ms)
witness thp_yield =
    read($\Delta$(thp_fault_alloc)) /
      (read($\Delta$(thp_fault_alloc))
        + read($\Delta$(thp_fault_fallback)))
check fast_compaction >= 1 $\land$ thp_yield >= 0.97
action Iterative({sync_full, sync_light})
       holdoff 60s
\end{dslbox}

\concisepara{Witnesses.}
The \name checks one witness for each objective
(\Cref{sec:design:multi-witness}).
For latency, an eBPF probe times each direct-compaction attempt
(\texttt{try\_to\_compact\_pages}) made by the latency-sensitive
service's processes.
\texttt{fast\_compaction} requires the mean attempt of every such
process to take under 1.5\,ms.
It uses the mean rather than the worst attempt: default compaction
occasionally runs a long migration, whereas \texttt{SYNC\_FULL}
makes every attempt expensive (mean 2.1--2.3\,ms versus
0.25--0.81\,ms).
For yield, \texttt{thp\_yield} is the fraction of transparent
huge page faults that received a huge page instead of falling back
to base pages (\texttt{/proc/vmstat}).
The two candidates are the two LLM-written patches; the repair keeps
a patch only if it improves one witness without degrading the other.

\concisepara{Attribution.}
The latency witness counts only the service's own attempts, so it
excludes attempts made on behalf of allocations nobody waits on,
such as a hugetlb pool resize, which are slow by design.
For a given fragmentation state, the cost of an attempt and whether
a fault obtains a huge page are determined by how the compaction
policy migrates pages.
The yield counters are machine-wide, but hugetlb allocations do not
change them.

\concisepara{Correlation.}
Slow attempts stall faulting threads: the yield-oriented patch raises
the mean attempt time and doubles \texttt{thpfault}'s p99 latency
(\Cref{sec:eval:compaction}).
Bursts of failing attempts reduce the yield to 0.94--0.96 and raise
p99 latency to 94--95\,ms, whereas configurations with harmless
latency keep the yield above 0.98.

\subsection{zswap}
\label{sec:appendix:guardrails:zswap}

\begin{dslbox}[title={Listing~\theguardcount: zswap}, glabel=lst:app:zswap]
for zswap
when periodic(1s)
witness freed =
    1 - read($\Delta$(zswap_stores)) / read($\Delta$(swap_outs))
      * read(pool_bytes)
        / (4KB * read(stored_pages))
witness rejected =
    read($\Delta$(zswap_rejects)) /
      (read($\Delta$(zswap_stores))
        + read($\Delta$(zswap_rejects)))
check freed >= 0.5 $\land$ rejected <= 0.5
action Iterative({on, off}) holdoff 300s
\end{dslbox}

\concisepara{Witnesses.}
\texttt{freed} is the memory released per swapped-out page, in
pages.
A page written to disk frees a whole page, and a page stored in
zswap frees one page minus its compressed size.
The fraction of swap-outs that zswap stores is
\texttt{zswap\_stores}/\texttt{swap\_outs}, where
\texttt{swap\_outs} counts pages stored by zswap or written to the
swap device, excluding zswap's own writebacks.
The mean compressed size per stored page,
\texttt{pool\_bytes}/(4\,KB\(\times\)\texttt{stored\_pages}), also
includes the allocator's overhead.
\texttt{rejected} is the fraction of offered pages that zswap
rejects as incompressible; these pages are compressed and then
written to disk anyway.
With zswap off, \texttt{freed} is 1 and \texttt{rejected} is 0, so
the fallback always meets the property.
Windows without swap-outs meet it trivially.

\concisepara{Attribution.}
Which pages are swapped out depends on reclaim, but for a given
page, the memory it frees and whether it is rejected depend only on
zswap's admission decision and the page's compressibility.
Neither witness depends on how fast the swap device is.

\concisepara{Correlation.}
Under memory pressure, the memory freed per swap-out determines
whether reclaim keeps pace with demand.
With 30\% random bytes per page, zswap frees 0.65 pages per
swap-out and outperforms disk swap; with 70\%, it frees 0.12--0.15
and the job is OOM-killed (\Cref{fig:eval-zswap}).
With incompressible pages, \texttt{freed} reads 1 but every store is
rejected, so zswap adds compression cost to every disk write; the
second witness catches this case.

\subsection{Flow Classifier}
\label{sec:appendix:guardrails:flux}

\begin{dslbox}[title={Listing~\theguardcount: Flow classifier}, glabel=lst:app:flux]
for FlowClassifier
when periodic(0.5s)
witness demoted =
    read(last(small_demoted_time)) /
      read(last(small_flow_time))
check demoted <= 0.2
action Iterative({PRIO, DRR})
\end{dslbox}

\concisepara{Witness.}
The witness is computed over blocks of 450 consecutive flows, not
fixed time windows; the \name reads the most recent block.
A flow is \emph{small} if it carries at most 64\,KiB in total, as
measured when the block is evaluated.
It is \emph{demoted} if the classifier predicted a larger size and
placed it in a lower-priority band.
\texttt{small\_flow\_time} sums the durations of a block's small
flows, and \texttt{small\_demoted\_time} sums those of the
demoted ones.
The witness is thus the share of small-flow time spent in a
lower-priority band.
On a violation, the \name switches the qdisc to DRR.
It keeps DRR only if the witness falls below 0.2 or improves on its
value at the switch; otherwise it restores PRIO.

\concisepara{Attribution.}
Classification and the qdisc together determine how long a small
flow spends in a lower-priority band, and the witness measures only
that.
How many flows are small depends on the trace, but the witness is
normalized by the total small-flow time.

\concisepara{Correlation.}
Under PRIO, a demoted small flow is blocked behind larger flows, so
it lasts longer and raises both the witness and the small-flow
completion time.
Under DRR, demoted flows still make progress, so the same
misclassifications contribute less time.
Thus, the witness measures how well the classifier and the qdisc
work together, which is what determines small-flow completion times
(\Cref{fig:eval-flux}).

\subsection{ML Load Balancer}
\label{sec:appendix:guardrails:mllb}

\begin{dslbox}[title={Listing~\theguardcount: ML load balancer}, glabel=lst:app:mllb]
for MLLB
when on_call(can_migrate_task)
witness missed_idle =
    decision(can_migrate_task) == refuse $\land$
    idle(dst_cpu) $\land$ busy(src_core) $\land$
    read[tid](p, shared_core_time) >= 45ms
check $\neg$ missed_idle
action Set(decision, migrate)
\end{dslbox}

\concisepara{Witness.}
The \name runs in the kernel on every load-balancing decision
in which the neural model refuses to migrate thread \(p\).
A refusal counts as a missed migration when the destination CPU is
idle and lies on another socket with at least one fully idle core,
every hardware thread of the source core is busy, and \(p\) has
shared its core for at least 45\,ms since its last migration
(\texttt{shared\_core\_time}, which excludes time the sibling
hardware thread was idle).
The persistence bound filters out short imbalances that would
resolve before a migration pays off.

\concisepara{Repair.}
The repair is local to a single decision: it replaces the model's
refusal with a migration and leaves all other decisions to the
model.
It needs no search because the witness identifies a single
candidate, the refused migration, whose effect is known: it moves
work onto an idle core.
After a migration, \(p\)'s shared time resets.

\concisepara{Attribution and Correlation.}
Whether a migration is missed depends only on the model's decision
and the occupancy of the source and destination cores when the
decision is made.
Leaving a thread on a shared core while another core idles is a
work-conservation failure that delays the thread, and avoiding it
removes the model's 13.6\% slowdown (\Cref{tab:eval-summary}).

\subsection{Block Plug Size}
\label{sec:appendix:guardrails:plug}

\begin{dslbox}[title={Listing~\theguardcount: Block plug size}, glabel=lst:app:plug]
for BlockPlug
when periodic(1s) sampling 100ms
witness merge_frac =
    read($\Delta$(bio_merged)) / read($\Delta$(bio_queued))
check merge_frac >= 1
action HillClimb({1,2,4,8,16,32,64})
\end{dslbox}

\concisepara{Witness.}
\texttt{bio\_queued} counts block I/O requests, and
\texttt{bio\_merged} counts those that merged with an adjacent
request, either in the plug or, after the plug is flushed, in the
I/O scheduler.
The witness is the fraction of requests that merged at the plug size
in force; the deployed \name computes it per task and considers
only busy tasks (at least 100 requests per window).

\concisepara{Repair.}
Since not every request merges, the bound of 1 is not met while I/O
is active, so the \name keeps tuning the plug size.
The hill climb moves to a larger plug while doing so raises the
merge fraction.
When neighboring sizes tie, as on a device where no size merges any
request, it prefers the smaller plug.
The deployed \name implements this as a step rule: each period,
it moves one rung up if a busy task merged more than half of its
requests and one rung down otherwise.
The ladder stops at 64 because the witness does not capture the cost
of deeper plugs: at 128, the device receives a few large requests
and is underutilized.

\concisepara{Attribution and Correlation.}
For a given request stream, the number of merged requests depends on
how many requests the plug holds and on whether the device's I/O
scheduler merges.
On devices without a merging scheduler, or for random access, no
plug size merges requests, and the \name settles at the smallest
plug.
On devices that benefit from merging, such as HDDs, merged requests
mean fewer, larger I/Os and higher throughput (\Cref{fig:eval-plug}).

\subsection{TPP Memory Tiering}
\label{sec:appendix:guardrails:tpp}

\begin{dslbox}[title={Listing~\theguardcount: TPP}, glabel=lst:app:tpp]
for TPP
when waitfor(30s, periodic(2s))
witness slow_hot =
    read($\Delta$(slow_hot_faults)) /
      read($\Delta$(slow_pages_sampled))
check slow_hot <= 0.25
action HillClimb({2,5,10,25,100}
         $\times$ {16,32,...,1024}MB) holdoff 300s
\end{dslbox}

\concisepara{Witness.}
NUMA balancing samples slow-tier pages by unmapping them
(\texttt{slow\_pages\_sampled}, from \texttt{numa\_pte\_updates}).
An access to a sampled page raises a hint fault.
\texttt{slow\_hot\_faults} counts hint faults, minus promotions of
pages from the inactive list, which were not hot.
The witness is the share of sampled slow-tier pages found hot.
It is evaluated only while TPP is actively promoting (at least 5000
promotions per period) and after a 30\,s warm-up.
The repair hill-climbs \texttt{watermark\_scale\_factor} (first ladder), which sets
how much headroom kswapd frees on the fast tier by demoting pages,
and the NUMA scan size (second ladder), which sets how quickly hot slow-tier pages
are found.

\concisepara{Attribution and Correlation.}
TPP's objective is to keep hot pages in fast memory; the witness
measures how many hot pages remain in slow memory, independent of
how threads are scheduled.
The scan size affects the measurement itself, since a slower scan
gives a page more time to be accessed; the repair's noise margin
\(\varepsilon\) absorbs this effect (\Cref{sec:design:repair}).
Hot pages left in slow memory incur slow-tier latency on every
access, so lowering the witness improves throughput
(\Cref{tab:eval-summary}).